\documentclass[aps,pop,reprint,superscriptaddress]{revtex4-2}
\usepackage{graphicx}
\usepackage{amsmath}
\usepackage{amssymb}
\usepackage{cmap}
\usepackage{hyperref}
\usepackage{booktabs}
\usepackage{float}
\usepackage{siunitx}
\usepackage{hyperref}
\usepackage{bm}
\usepackage{soul}
\usepackage[caption=false]{subfig}

\begin{document}

\title{Acceleration and Heating of Ions by Superposition of Counter Propagating Circularly Polarized Laser Pulses in Relativistically Transparent Overdense Unmagnetized Plasma}

\author{Priyank Bhardwaj}
\email[]{priyankphy9r@gmail.com}
\affiliation{Department of Physics, Sardar Vallabhbhai National Institute of Technology, Surat-395 007, India}

\author{Mithun Karmakar}
\email[Corresponding author: ]{mithun.karmakar1@gmail.com}
\affiliation{Department of Physics, Sardar Vallabhbhai National Institute of Technology, Surat-395 007, India}

\author{L K Saini}
\email[]{lks@phy.svnit.ac.in}
\affiliation{Department of Physics, Sardar Vallabhbhai National Institute of Technology, Surat-395 007, India}

%
%
%
%
%

\date{\today}

\begin{abstract}

The transmission characteristics of circularly polarized (CP) laser pulses in overdense plasma have been investigated using fully relativistic particle-in-cell (PIC) simulations. A well-established analytical model reveals that CP electromagnetic waves can transmit through overdense plasma within a restricted range of laser intensity and frequency, which has been confirmed by detailed one-dimensional (1D3V) PIC simulations. This apparent transparency of overdense plasma to electromagnetic waves has been utilized to devise a mechanism for ion heating and energization. A comprehensive theoretical analysis, supplemented by PIC simulations, demonstrates that a standing wave is formed by the superposition of two counter-propagating CP waves inside an overdense, unmagnetized plasma. The associated ponderomotive force generates a longitudinal electrostatic field of appreciable amplitude, providing a channel for energy transfer from the laser to the ions. The simulations describe the nonlinear evolution of this longitudinal standing wave during the interaction of laser pulses with a slab of high-density plasma, and the subsequent ion acceleration and heating. Ponderomotive response of the laser pulses, followed by the longitudinal charge-separation field sustained by the standing wave, drives two ion streams that converge at the slab center which results in localized ion heating. Particle-resolved work integrals confirm that the longitudinal electric field accounts for the full ion energy gain. Counter-propagating CP pulses can thus heat and energize ions in an unmagnetized overdense plasma via relativistic self-induced transparency. This efficient method of ion energization can be a suitable mechanism for laboratory laser plasma heating and acceleration.
\end{abstract}

\maketitle
\section{Introduction}

The interaction of relativistically intense laser pulses with plasma is a central problem in modern plasma physics, with relevance to inertial confinement fusion, fast ignition, compact particle acceleration, high  energy density matter, laboratory astrophysics, and bright secondary radiation sources \cite{Mourou2006, Macchi2013, Tabak1994, Remington2006, Drake2006}. When the normalized laser amplitude $a_0 = eE_0 / m_e \omega_0 c$ approaches or exceeds unity, the electron quiver motion becomes relativistic within a laser period\cite{kruer2003}. In this regime, the effective electron inertia, plasma frequency, electromagnetic cutoff condition, absorption channels, and collective wave dynamics are all modified from their linear limits \cite{Mourou2006, Akhiezer1956, Dawson1959, Tajima1979}. Consequently, electromagnetic energy can be converted into electrostatic fields, energetic particles, and thermal plasma populations through nonlinear processes such as relativistic transparency, wake excitation, wave breaking, phase mixing, collisionless absorption, and field collapse \cite{Esarey2009, Sengupta2009, Verma2012, karmakar2016}.

The theoretical foundation for nonlinear relativistic plasma wave propagation was laid by Akhiezer and Polovin, who derived self consistent large amplitude electromagnetic wave solutions in a cold relativistic plasma.\cite{Akhiezer1956}. Dawson later showed that nonlinear plasma oscillations are limited by wave breaking, in which the coherent fluid motion becomes multivalued and wave energy is converted into particle kinetic energy \cite{Dawson1959}. These works established the physical basis for understanding how intense collective fields lose coherence and produce particle heating. Subsequent studies extended this picture by showing that relativistic plasma waves can break or phase mix because of high density perturbations, space dependence of the chracteristic oscillation frequency, and kinetic effects \cite{Sengupta2009, Verma2012, karmakar2016}. 

 The seminal work by Tajima and Dawson showed that an intense laser pulse can excite large amplitude plasma waves suitable for charged particle acceleration \cite{Tajima1979}. 
 In underdense plasmas, this physics is often discussed in the context of wakefield excitation. In overdense plasmas, however, the interaction is more complex because the laser may be reflected, absorbed, or partially transmitted depending on the density profile, pulse duration, polarization, and relativistic transparency condition \cite{Kaw1970, Siminos2012, Yin2007, Pazzaglia2020, yang2015}. This makes the high density regime particularly attractive for laser plasma interactions, as it combines laser penetration with high plasma density, enabling volumetric energy deposition and efficient ion acceleration, enhanced absorption, plasma heating, and high energy density plasma generation\cite{Pazzaglia2020,Bin2015,Vladisavlevici2023,Karaki2025}. In such plasmas, the laser propagation length can exceed the classical skin depth when relativistic effects reduce the effective plasma frequency. Circularly polarized laser pulses are particularly attractive for studying relativistic propagation because their smooth electron response minimizes rapid oscillatory electron motion, allowing the nonlinear propagation of intense electromagnetic waves to be investigated in a more controlled manner\cite{Kaw1970, Henig2009, Gibbon2005}. For sufficiently intense circularly polarized radiation, the relativistic mass increment of electrons lowers the effective cutoff frequency, enabling propagation through a plasma that would be opaque in linear theory \cite{Kaw1970,Robinson2009, Kim2015, karmakar2021}. There is evidence that CP laser can propagate inside the overdense plasma and heating of charged particles can be done in presence of magnetic field\cite{luan2016, ma2016, wu2020}.

Ion heating remains a major challenge by the process of laser plasma interaction. In many laser plasma systems, laser energy is first coupled primarily to electrons, while ions gain energy indirectly through collisions, sheath fields, shocks, expansion fields, or electrostatic turbulence \cite{roth2001,Wilks2001,Wei2004}. However, a diffrent pathway has been developed by Sano \textit{et al.},\cite{Sano2019} who demonstrated that standing whistler waves formed by counterpropagating waves in magnetized overdense plasmas can efficiently heat ions to tens of Kev through the generation and collapse of longitudinal electrostatic fields with significant laser to ion energy conversion\cite{Sano2019, Sano2020a, Sano2020b, Sano_TwoColor}. Sano \textit{et al.} in 2017, have described whistler wave heating through cyclotron resonance in dense plasma. They have pridicted the maximum ion energy gain of the order of $7.3 Mev$ without any external magnetic field\cite{Sano2017}.
They have further extended the analysis of whistler wave ion heating by choosing multi ion spsecies such as Deutrium-Tritium $(D-T)$ ice and solid amonia borane. The ion temprature of few KeV has been reported by their multidimensional PIC simulation studies\cite{Sano2020a}. Propagating characterstics of circularly polarised electomagnetic waves in magnetised plasma has been studied previously. They have demonstrated how linearly polarised waves convert into circular polarised waves\cite{Sano2020b}.The relativistic extension of this problem was developed by Karmakar \textit{et al.}\cite{karmakar2021}. Because the refractive index of a relativistically intense whistler wave depends on the electron Lorentz factor, the relativistic mass increase makes the electrons more sluggish, which reduces the electron current and hence the amplitude of the electrostatic standing wave relative to the non-relativistic prediction. A standing whistler wave does not even require two laser beams, Choudhury and Das~\cite{Choudhury2026} showed that when a single right circularly polarized pulse propagates through a magnetized overdense foil, its reflection from the rear surface forms a standing whistler wave inside the target. However, this mechanism relies on a strong externally applied magnetic field to sustain whistler wave propagation in overdense plasmas, making its experimental implementation challenging at relativistic laser intensities. This limitation motivates the exploration of standing wave mediated ion energisation and  heating in unmagnetized overdense plasmas. Self-consistent fluid studies have further shown that, in this regime of self-induced transparency, circularly polarized radiation can carry its energy into an overdense plasma through slowly moving soliton like structures~\cite{Tushentsov2001}.
A possible route is suggested by the relativistic nonlinear propagation theory of Kaw and Dawson \cite{Kaw1970}. They showed that an intense electromagnetic wave can propagate in a cold overdense plasma when the laser frequency lies above the relativistically modified cutoff frequency but below the ordinary plasma frequency. In simplified form, this condition may be written 
as $ \omega_L < \omega_0 < \omega_p$,  $\omega_L = \omega_p \left(1 + a_0^2\right)^{-1/4}$. Here, $\omega_L$ is the relativistically modified plasma frequency cutoff and $\omega_0$ is the laser frequency. Thus, although the plasma is linearly overdense because $\omega_0 < \omega_p$, relativistic nonlinear propagation becomes possible when $\omega_0 > \omega_L$. This condition suggests that circularly polarized laser pulses may penetrate an overdense plasma without requiring external magnetic field.

The mechanism proposed here is based on the superposition of counterpropagating electromagnetic waves within a dense plasma. We have perfomed PIC simulation in which the laser and plasma parameters are chosen to satisfy the Kaw Dawson nonlinear propagation criterion, enabling relativistic propagation and the subsequent overlap of the transmitted fields within an unmagnetized plasma. We then consider two counterpropagating circularly polarized laser pulses launched from opposite sides in an overdense plasma consisting of a uniform bulk region connected by density ramps on both sides. We present an analytical theory describing the superposition of these waves inside the bulk plasma and a standing wave formartion associated with a longitudinal field generation and ion heating.  This configuration provides a path for standing wave mediating  ion nergization and localised heating in unmagnetized overdense plasma. 

The paper is structured as follows. In section II, we  solve the basic fluid equations for relativistic propagation by revisiting the analysis made by Akheizer and Polovin \cite{Akhiezer1956} and Kaw Dawson \cite{Kaw1970}. The description of PIC simulation model and parameters associated with laser and plasma are provided in Section III. In section IV,  we invesitigates the nonlinear transmission characteristics of a single circularly polarized laser pulse inside an overdense plasma. Section V describes the detailed theory of the interaction of two counter propagating circularly polarized laser pulses inside the plasma and excitation of associated longitudinal electrostatic field.  The simulation results for counterpropagating CP wave propagation and field evolution are described in Section VI. In Section VII, we analyze ion dynamics, localized heating, energization, and the particle-resolved electrostatic work. Finally, Section VIII summarizes the key findings and conclusions of this work.

\section{Basic Formulation}
 We start our investigation of the transmission characteristics of EM waves in overdense plasma by revisting the theoretical analysis developed by Akheizer and Polovin \cite{Akhiezer1956} and Kaw-Dawson \cite{Kaw1970}. The predicted results regarding the relativistic transparency of laser pulse in overdense plasma by Kaw-Dawson has been re-confirmed by our simple one dimensional Particle-in-Cell (PIC) simulation. The basic set of equations describing interaction of electromagnetic wave with plasma comprising of cold relativistic electron fluid, and fixed neutralizing ion background can be written as\cite{Akhiezer1956,Kaw1970}:
\begin{equation}
    \nabla \times \mathbf{E} = -\frac{1}{c} \frac{\partial \mathbf{H}}{\partial t}
\end{equation}
\begin{equation}
    \nabla \times \mathbf{H} = \frac{1}{c} \frac{\partial \mathbf{E}}{\partial t} + \frac{4\pi}{c} ne\mathbf{v}
\end{equation}
\begin{equation}
    \nabla\cdot\mathbf{E} = 4\pi e(n-n_0)
\end{equation}
\begin{equation}
	\nabla\cdot\mathbf{H} = 0
\end{equation}

\begin{equation}
	\frac{\partial \mathbf{p}}{\partial t} + (\mathbf{v}\cdot\nabla)\mathbf{p}=e\mathbf{E}+\frac{e}{c}(\mathbf{v}\times\mathbf{H})
\end{equation}

Where	$\mathbf{p}=\frac{m\mathbf{v}}{\sqrt{1-\frac{\mathbf{v^2}}{c^2}}}$   and $n_0$ is the equilibrium density. Other variables used here have their usual meaning as described in the Akheizer and Polovin \cite{Akhiezer1956} and Kaw Dawson papers \cite{Kaw1970}.

We seek a solution of the above equations in terms of the varible $\varsigma=x-Vt$, $\beta=V/c$, $\boldsymbol\rho=\mathbf p/mc$, $\xi=(\omega_p/c)\varsigma$. The pure transverse wave can be obtained by setting $\rho_x=0$ and the normalized momenta along y and z direction respectively can be given as:

\begin{equation}
\rho_y=\rho_0\cos\omega_0\!\left(t-\tfrac{x}{u}\right)
\end{equation}

\begin{equation}
\rho_z=\rho_0\sin\omega_0\!\left(t-\tfrac{x}{u}\right)
\end{equation}

\begin{equation}
\rho_0^2={\rm const}
\end{equation}

Finallly we obtain the following dispersion relation  
\begin{equation}
\omega_0=\omega_p\,\beta(\beta^2-1)^{-1/2}(1+\rho_0^2)^{-1/4},
\end{equation}

The transverse electric fields are expresed as 
\begin{equation}
E_y=\frac{mc\omega_0\rho_0}{e}\sin\!\Big(\frac{\omega_0\xi}{u}\Big),
\end{equation}

\begin{equation}
E_z=\frac{mc\omega_0\rho_0}{e}\cos\!\Big(\frac{\omega_0\xi}{u}\Big).
\end{equation}

Writing $a_0\equiv \rho_0=eE_0/(mc\omega_0)$ with $E_0^2 = E_y^2 +E_z^2$ for the normalized wave amplitude. 

 This results in the following expression for the dielectric constant as obtained by Kaw Dawson \cite{Kaw1970} in the relativistic situation: 
\[
\varepsilon=1-\frac{\omega_p^2}{\omega_0^2}\big(1+a_0^2\big)^{-1/2},\qquad N=\sqrt{\varepsilon}=1/\beta .
\]
At high intensity ($a_0\gtrsim1$) the relativistic mass increase reduces the effective $\omega_p$, so $\varepsilon>0$ even for $\omega_0<\omega_p$, an initially overdense, unmagnetized plasma becomes 
transparent\cite{Kim2015}.

Therefor it is evident that even if the plasma is overdense, circularly polarised electromagnetic wave with the frquency range
\begin{equation}
\omega_L < \omega_0 < \omega_p, 
\end{equation}
with $\omega_L = \omega_p \left(1 + a_0^2\right)^{-1/4}$, can propagate through the plasma.



For a circularly polarized electromagnetic wave, the normalized amplitude of the incident laser is defined as $a_0$, where $E_0$ is the electric field amplitude of the incident laser in vacuum and $\omega_0$ is its angular frequency. The corresponding wavelength and wavenumber can denoted by $\lambda_0$ and $k_0$, respectively, with $\omega_0=\frac{2\pi c}{\lambda_0}, \qquad k_0=\frac{\omega_0}{c}$. The relativistic factor associated with the incident CP wave is identified as $\gamma_0=\sqrt{1+a_0^2}$.
Following the relativistic cold plasma treatment of Kaw and Dawson, the
relativistic increase in the effective electron inertia modifies the plasma response through the effective plasma frequency, $\omega_{p \mathrm{eff}}=\frac{\omega_{p}}{\sqrt{\gamma_0}}$, where the cold electron plasma frequency corresponding to the bulk electron
density $n_0$ is $\omega_{p}=\sqrt{\frac{n_0 e^2}{\epsilon_0 m_e}}$.

The corresponding relativistic dispersion relation is therefore
\begin{equation}
k^2c^2
=
\omega_0^2
-
\frac{\omega_{p}^2}{\gamma_0}.
\label{eq:rel_dispersion}
\end{equation}

Introducing the classical critical density $n_c=\frac{\epsilon_0m_e\omega_0^2}{e^2}$, Eq.~\ref{eq:rel_dispersion} can be written in normalized form as
\begin{equation}
\frac{k^2c^2}{\omega_0^2}
=
1-\frac{n_0}{\gamma_0 n_c}.
\label{eq:normalized_dispersion}
\end{equation}

Hence, a real propagation wavenumber requires for the wave should be $\frac{n_0}{\gamma_0 n_c}<1$. 

\section{PIC Simulation Setup}
We perform one-dimensional three-velocity (1D3V) particle-in-cell (PIC) simulations using the fully relativistic \textsc{epoch} code ~\cite{arber2015} to study the propagation of circularly polarized (CP) waves in dense plasma. We first consider a single circularly polarized laser pulse incident from the left boundary ($x_{\min} = 0$) to examine relativistic self-induced transparency and traveling-wave propagation through the bulk plasma. Launching an identical counter-propagating circularly polarized laser pulse from the opposite boundary ($x_{\max} = 40\,\mu\mathrm{m}$), we then investigate field overlap, standing-wave formation, and the resulting collisionless ion heating. Each CP pulse is constructed from two orthogonal linearly polarized components ($\hat{\mathbf{y}}$ with phase $0$ and $\hat{\mathbf{z}}$ with phase $\pi/2$) sharing the same laboratory-frame rotation sense so that their superposition forms a standing wave upon overlap. Each pulse follows a smooth trapezoidal temporal envelope consisting of a $10\,\mathrm{fs}$ $\sin^2$ rising edge, a $150\,\mathrm{fs}$ flat-top plateau, and a $10\,\mathrm{fs}$ $\cos^2$ falling edge (total duration $170\,\mathrm{fs}$). The laser carrier wavelength is $\lambda_0 = 0.8\,\mu\mathrm{m}$, and the peak intensity of each orthogonal transverse component is $I_0 = 5.352 \times 10^{19}\,\mathrm{W\,cm^{-2}}$, corresponding to a normalized vector potential of $a_0 = eE_0/(m_e c \omega_0) = 5.0$ per component (total circularly polarized intensity $2I_0 = 1.070 \times 10^{20}\,\mathrm{W\,cm^{-2}}$ per beam), placing the interaction in the strongly relativistic regime.

The one-dimensional simulation box extends from $x = 0$ to $40\,\mu\mathrm{m}$ with open wave-injection boundaries (\texttt{simple\_laser}) at both ends and is discretized into $5000$ uniform grid cells, corresponding to a spatial resolution of $\Delta x = 8\,\mathrm{nm}$ ($\lambda_0/100$), with a Courant multiplier of $0.95$ and total simulation time $t_{\mathrm{end}} = 660\,\mathrm{fs}$. A total of $400$ macroparticles per cell are used for both electrons and ions. The unmagnetized ($B_{x0} = 0$) hydrogen plasma consists of electrons with an initial temperature of $T_e = 100\,\mathrm{eV}$ and singly charged ions ($Z = 1$) with an initial temperature of $T_i = 10\,\mathrm{eV}$ and an ion-to-electron mass ratio of $m_i/m_e = 1836.2$. The maximum plateau electron density is $n_0 = 1.916 \times 10^{27}\,\mathrm{m^{-3}}$ ($\approx 1.1\,n_c$ for $\lambda_0 = 0.8\,\mu\mathrm{m}$). The plasma target has a total thickness of $4\,\mu\mathrm{m}$ ($5\lambda_0$) centered at $x = 20\,\mu\mathrm{m}$, composed of a uniform bulk region extending from $x = 18.4$ to $21.6\,\mu\mathrm{m}$ connected to linear density ramps of $0.4\,\mu\mathrm{m}$ length on both the front and rear sides ($18.0\text{--}18.4\,\mu\mathrm{m}$ and $21.6\text{--}22.0\,\mu\mathrm{m}$, respectively). Electromagnetic fields and species moments (number densities, mean kinetic energies, and current densities) are recorded every $0.667\,\mathrm{fs}$ ($\approx T_0/4$), while individual particle phase-space coordinates ($x, p_x, p_y, p_z$), macroparticle weights, and unique particle identifiers are tracked every $10.0\,\mathrm{fs}$ across the entire $660\,\mathrm{fs}$ simulation and every $2.0\,\mathrm{fs}$ across the primary interaction window from $t = 50$ to $320\,\mathrm{fs}$. In addition, a 2D3V simulation with otherwise identical physical parameters was performed to assess transverse effects Sec.~\ref{sec:2d}.

\section{ SINGLE CP WAVE PROPAGATION}
\label{sec:single_cp}

The classical critical density is $n_c \simeq 1.74 \times 10^{27}\ \mathrm{m^{-3}}$, giving $\frac{n_0}{n_c} \simeq 1.10$ corresponding to the parameters considered here, viz.\ $\lambda_0 = 0.8\ \mu\mathrm{m}$, $n_0 = 1.92 \times 10^{27}\ \mathrm{m^{-3}}$, and an incident vacuum electric field amplitude $E_0 = a_0 m_e c \omega_0 / e \simeq 2.01 \times 10^{13}\ \mathrm{V\,m^{-1}}$ (normalised amplitude $a_0 = 5.0$). Thus, the unperturbed plasma is slightly overdense with respect to the classical critical density. However, the relativistic factor is
\begin{equation}
\gamma_0 = \sqrt{1 + \left(\frac{e E_0}{m_e c \omega_0}\right)^2} = \sqrt{1 + 5.0^2} \simeq 5.10,
\label{eq:gamma0}
\end{equation}
which gives $\frac{n_0}{\gamma_0 n_c} \simeq 0.22 \ll 1$. As evident from the relativistic dispersion relation, the relativistic circularly polarized (CP) wave possesses a real propagation wavenumber (normalized),
\begin{equation}
\frac{k}{k_0} = \left(1 - \frac{n_0}{\gamma_0 n_c}\right)^{1/2} \simeq 0.89, \qquad k_0 = \frac{\omega_0}{c}.
\label{eq:k_norm}
\end{equation}
The analytical condition therefore permits propagation of the relativistic CP wave through the initially overdense plasma.

\begin{figure}[!htbp]
\centering
\textbf{(a)}\\[-2pt]
\includegraphics[width=\columnwidth]{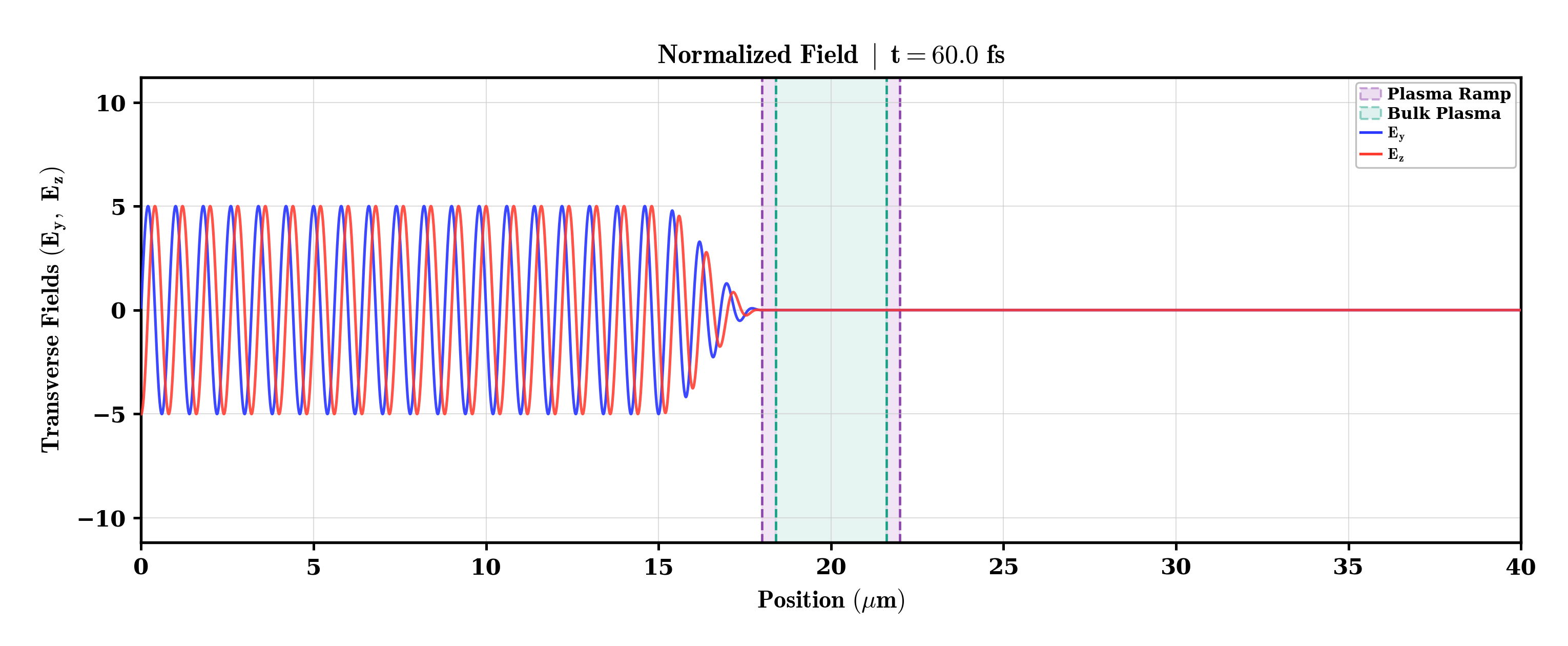}\\[3pt]
\textbf{(b)}\\[-2pt]
\includegraphics[width=\columnwidth]{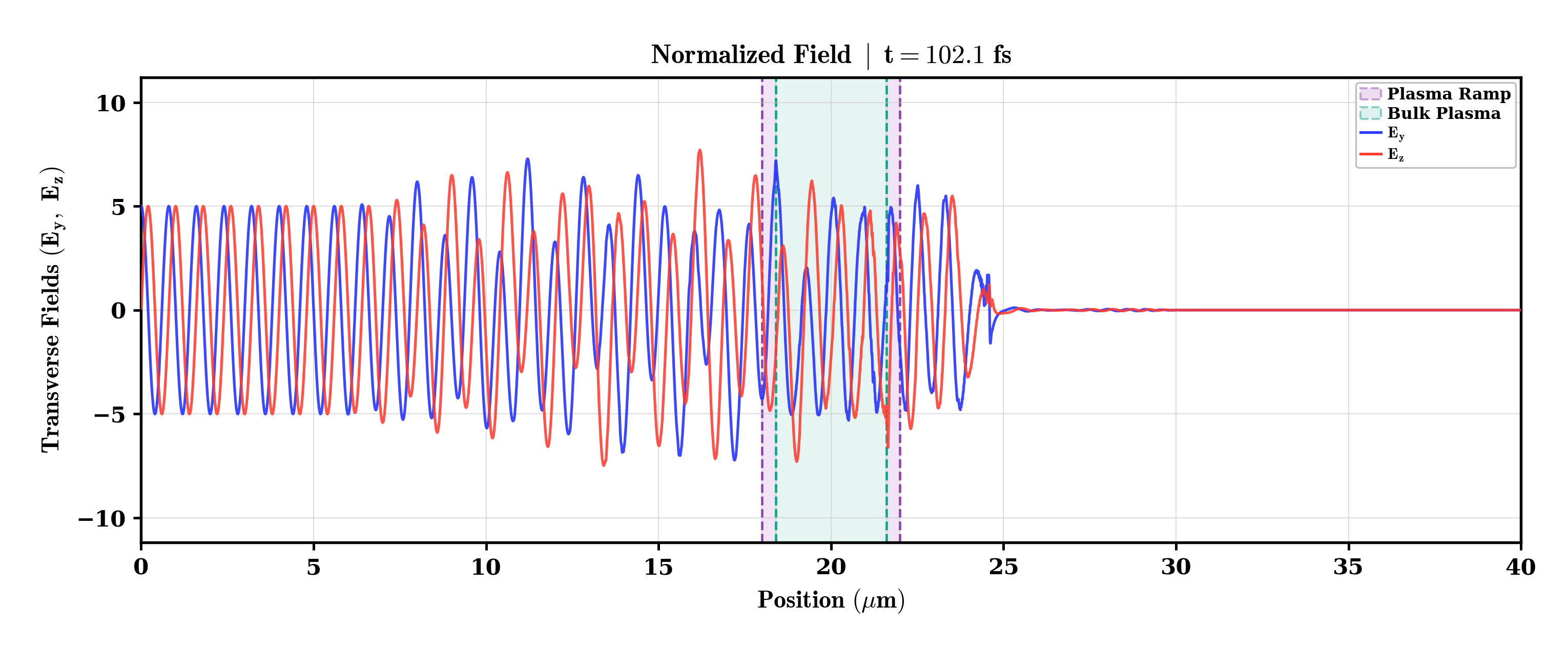}
\caption{Spatial profiles of the normalized transverse electric field components $E_y$ (blue) and $E_z$ (red), normalized to $E_{\mathrm{rel}} = m_e c \omega_0 / e = E_0 / a_0$, for a single circularly polarized laser pulse ($a_0 = 5.0$, $\lambda_0 = 0.8\ \mu\mathrm{m}$) incident from $x = 0$ onto an unmagnetized plasma slab ($n_0 = 1.1\,n_c$). Shaded purple regions ($18.0\text{--}18.4\ \mu\mathrm{m}$ and $21.6\text{--}22.0\ \mu\mathrm{m}$) indicate the $0.4\ \mu\mathrm{m}$ linear density ramps, and the shaded teal region ($18.4\text{--}21.6\ \mu\mathrm{m}$) denotes the uniform bulk plasma. (a) At $t = 60.0\ \mathrm{fs}$, the rising front of the flat-top pulse reaches the front ramp while the plasma interior remains unperturbed. (b) At $t = 102.1\ \mathrm{fs}$, the circularly polarized wave propagates coherently across the bulk slab as a traveling wave with $k/k_0 \simeq 0.89$ and emerges into the rear vacuum region ($x > 22.0\ \mu\mathrm{m}$) with nearly unattenuated amplitude.}
\label{fig:single_cp}
\end{figure}

Figure~\ref{fig:single_cp} illustrates the propagation dynamics of a single CP laser pulse in the overdense plasma slab, where all electric field components are normalized to $E_{\mathrm{rel}} = m_e c \omega_0 / e = E_0 / a_0 \simeq 4.01 \times 10^{12}\ \mathrm{V\,m^{-1}}$. Figure~\ref{fig:single_cp}(a), corresponding to $t = 60.0\ \mathrm{fs}$, shows the incident flat-top CP laser pulse propagating through vacuum ($x < 18.0\ \mu\mathrm{m}$) prior to entering the target, with orthogonal transverse electric field components $E_y$ and $E_z$ oscillating with normalized peak amplitude $E_0 / E_{\mathrm{rel}} = 5.0$ and a relative phase shift of $\pi/2$. At this stage, the $10\ \mathrm{fs}$ $\sin^2$ rising front has just reached the front density ramp ($x = 18.0\ \mu\mathrm{m}$), while both the uniform bulk plasma ($18.4 \le x \le 21.6\ \mu\mathrm{m}$) and the rear vacuum region ($x > 22.0\ \mu\mathrm{m}$) remain completely field free. The $0.4\ \mu\mathrm{m}$ linear density ramps at the front ($18.0\text{--}18.4\ \mu\mathrm{m}$) and rear ($21.6\text{--}22.0\ \mu\mathrm{m}$) boundaries provide a smooth transition between vacuum and the uniform bulk plasma so that the incident CP pulse enters the slab without abrupt surface reflection. The same target profile is retained in the counter-propagating simulations so that the field overlap and the subsequent plasma response are evaluated under identical plasma conditions.

As the interaction progresses, Fig.~\ref{fig:single_cp}(b) ($t = 102.1\ \mathrm{fs}$) demonstrates that the laser pulse has propagated completely across the $4.0\ \mu\mathrm{m}$ plasma slab and emerged into the rear vacuum region ($x > 22.0\ \mu\mathrm{m}$). Throughout the bulk plasma ($18.4 \le x \le 21.6\ \mu\mathrm{m}$), $E_y$ and $E_z$ exhibit coherent, regular spatial oscillations with a well-defined wavelength $\lambda = \lambda_0 / (k/k_0) \simeq 0.90\ \mu\mathrm{m}$ (corresponding to $k/k_0 \simeq 0.89$) and advance at the relativistic group velocity $v_g = c(k/k_0) \simeq 0.89\,c$, confirming traveling-wave propagation. Furthermore, $E_y$ and $E_z$ maintain equal peak amplitudes and a constant $\pi/2$ quadrature phase difference inside the bulk, verifying that the wave preserves its circular polarization ($|E_\perp| = \sqrt{E_y^2 + E_z^2} \approx \mathrm{const}$) throughout transit. Beyond the rear ramp ($22.0 \le x \le 24.8\ \mu\mathrm{m}$), the transmitted CP wave packet propagates freely into vacuum with near-unity normalized amplitude ($E_{\mathrm{trans}}/E_{\mathrm{rel}} \simeq 4.8\text{--}5.0$), directly confirming forward energy transmission through the target.

From the field profile in Fig.~\ref{fig:single_cp}(b), the incident flat-top electric field amplitude is $E_{\mathrm{inc}} = E_0$ ($E_{\mathrm{inc}}/E_{\mathrm{rel}} = 5.0$), while the electromagnetic wave established inside the bulk plasma maintains a nearly unattenuated amplitude $E_{\mathrm{inside}}/E_{\mathrm{rel}} \simeq 4.8\text{--}5.0$. The relative electric field amplitude inside the plasma is therefore
\begin{equation}
\frac{E_{\mathrm{inside}}}{E_{\mathrm{inc}}} \simeq \frac{4.9}{5.0} \simeq 0.98.
\label{eq:E_ratio}
\end{equation}
Evaluating the relativistic transparency condition self-consistently with the internal electric field amplitude $E_{\mathrm{inside}} \simeq 0.98\,E_0$ ($E_{\mathrm{inside}}/E_{\mathrm{rel}} \simeq 4.9$) yields $\gamma_{\mathrm{inside}} = [1 + (e E_{\mathrm{inside}} / m_e c \omega_0)^2]^{1/2} \simeq 5.00$, giving $\frac{n_0}{\gamma_{\mathrm{inside}} n_c} \simeq 0.22 \ll 1$ and $\frac{k}{k_0} = \left(1 - \frac{n_0}{\gamma_{\mathrm{inside}} n_c}\right)^{1/2} \simeq 0.88$, in close agreement with Eq.~(\ref{eq:k_norm}) and with the spatial periodicity observed in Fig.~\ref{fig:single_cp}(b). These results confirm that nearly the entire incident electromagnetic field amplitude is sustained as a propagating CP traveling wave inside the plasma, providing the self-consistent field structure required for the counterpropagating configuration, where the overlap of two such waves forms a standing wave that drives longitudinal electrostatic fields and  collisionless ion heating.

\subsection{Self-Consistent Internal Field and Bulk Wavenumber Spectrum}
\label{sec:single_cp_spectrum}

Because relativistic self-induced transparency depends on the local electric field sustained inside the plasma rather than the incident vacuum amplitude alone, the propagation condition is also evaluated using the internal field amplitude observed in Fig.~\ref{fig:single_cp}(b). While the incident flat-top pulse has a vacuum electric field amplitude $E_{\mathrm{inc}} = E_0$ ($E_{\mathrm{inc}}/E_{\mathrm{rel}} = 5.0$), the circularly polarized wave inside the uniform bulk slab ($18.4 \le x \le 21.6\ \mu\mathrm{m}$) maintains an amplitude of $E_{\mathrm{inside}}/E_{\mathrm{rel}} \simeq 4.8\text{--}5.0$. The ratio of the internal to incident field amplitude is therefore
\begin{equation}
\frac{E_{\mathrm{inside}}}{E_{\mathrm{inc}}} \simeq \frac{4.9}{5.0} \simeq 0.98.
\label{eq:E_ratio}
\end{equation}
Evaluating the relativistic Lorentz factor and effective plasma density with this internal amplitude ($E_{\mathrm{inside}} \simeq 0.98\,E_0$, or $E_{\mathrm{inside}}/E_{\mathrm{rel}} \simeq 4.9$) gives
\begin{equation}
\begin{gathered}
\gamma_{\mathrm{inside}} = \bigl[1 + (E_{\mathrm{inside}} / E_{\mathrm{rel}})^2\bigr]^{1/2} \simeq 5.00, \\
\frac{n_0}{\gamma_{\mathrm{inside}} n_c} \simeq 0.22 < 1,
\end{gathered}
\label{eq:gamma_inside}
\end{equation}
which yields an idealized uniform-density dispersion estimate of
\begin{equation}
\frac{k}{k_0} = \left(1 - \frac{n_0}{\gamma_{\mathrm{inside}} n_c}\right)^{\!1/2} \simeq 0.88,
\label{eq:k_inside}
\end{equation}
close to the vacuum-amplitude estimate in Eq.~(\ref{eq:k_norm}) ($k/k_0 \simeq 0.89$). These values indicate that the slab remains within the relativistically transparent regime during pulse transit rather than operating near the cutoff boundary.

\begin{figure}[!ht]
\centering
\textbf{(a)}\\[-2pt]
\includegraphics[width=\columnwidth, height=5cm]{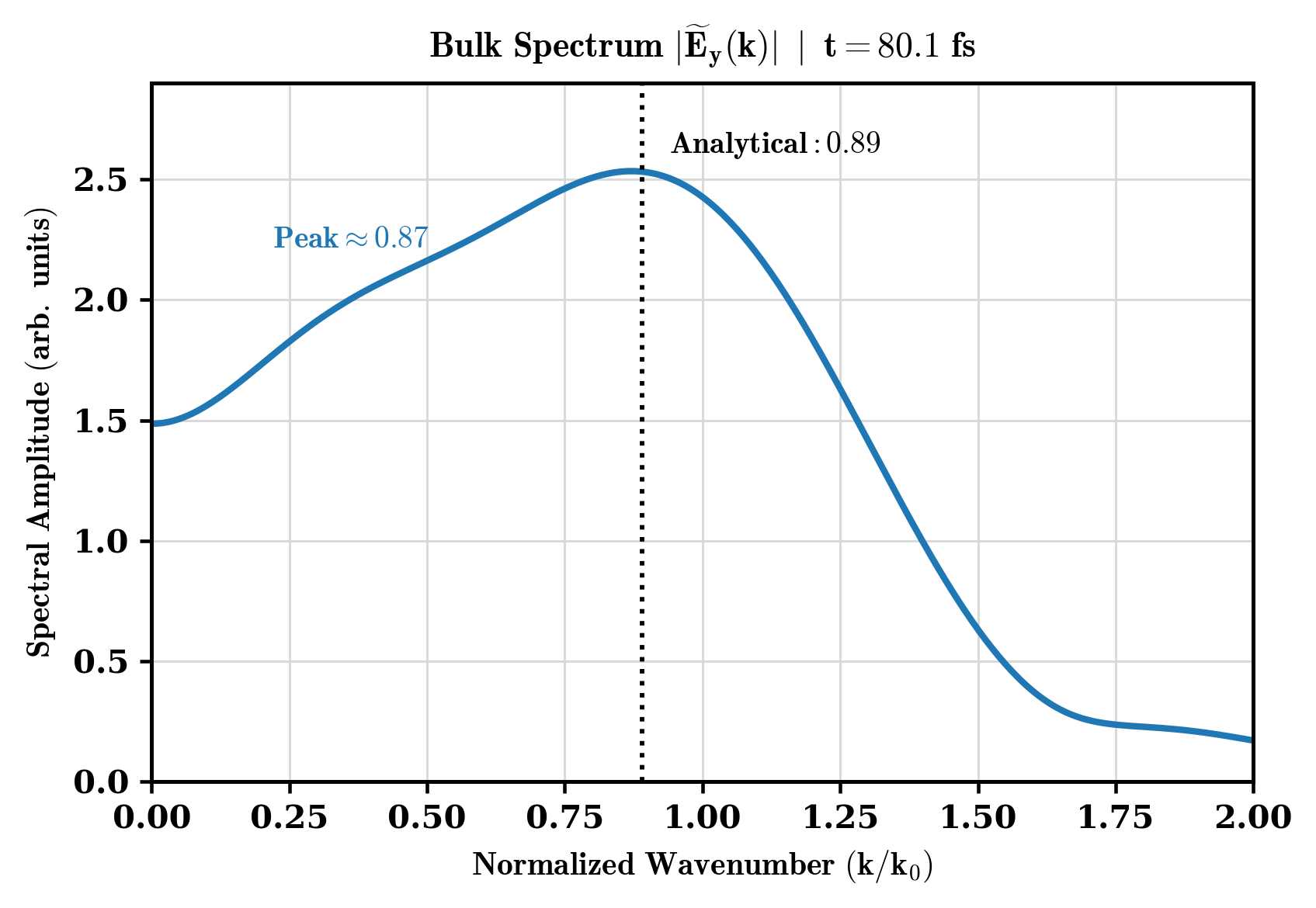}\\[2pt]
\textbf{(b)}\\[-2pt]
\includegraphics[width=\columnwidth, height=5cm]{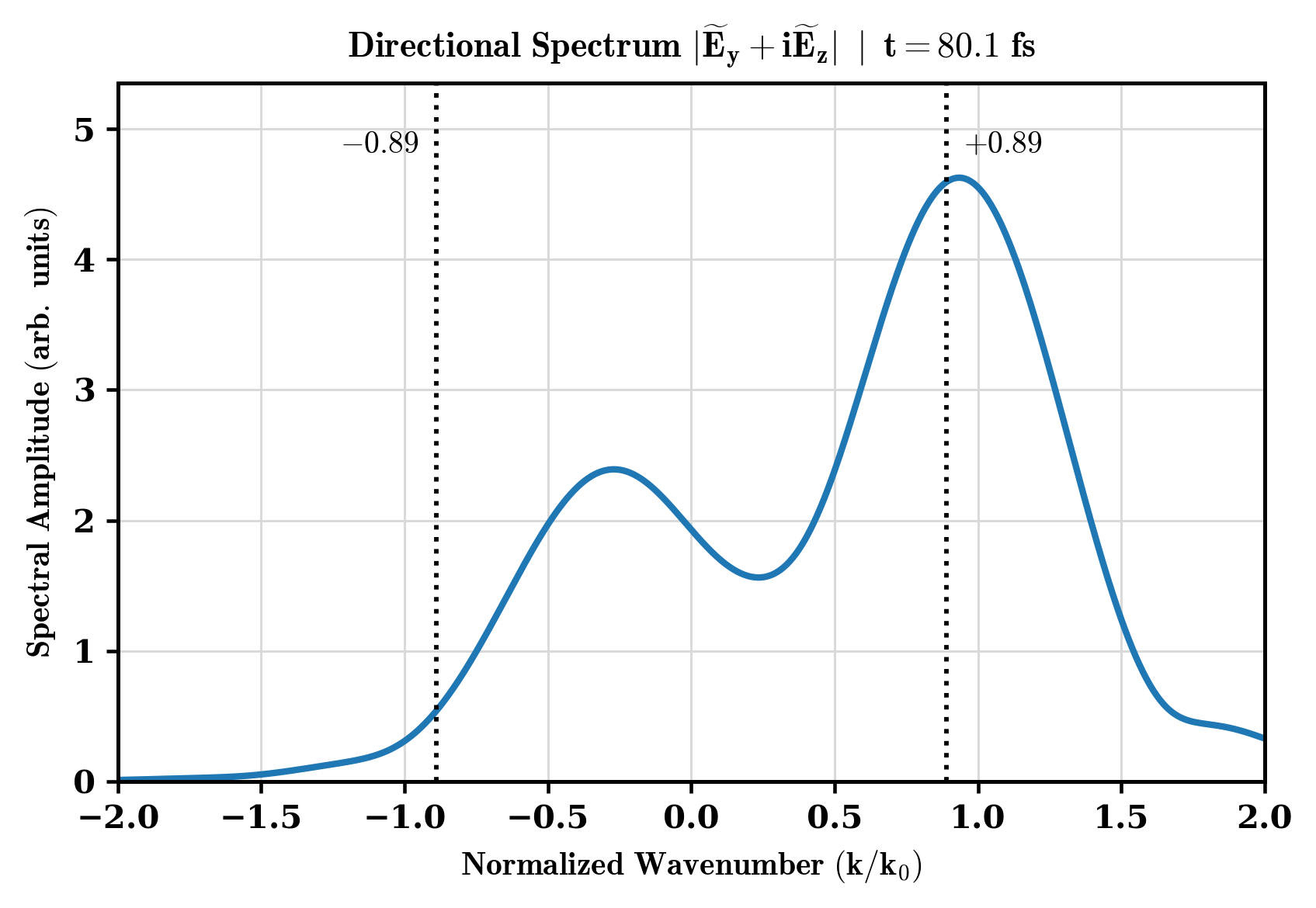}
\caption{Spatial Fourier spectra of the transverse electric field inside the uniform bulk plasma ($18.4 \le x \le 21.6\ \mu\mathrm{m}$) at $t = 80.1\ \mathrm{fs}$ for the single-CP simulation ($a_0 = 5.0$, $\lambda_0 = 0.8\ \mu\mathrm{m}$, $n_0 = 1.1\,n_c$): (a) normalized wavenumber spectrum $|\widetilde{E}_y(k)|$, showing a broad spectral maximum near $k/k_0 \approx 0.87$, and (b) directional helical spectrum $|\widetilde{E}_y(k) + i\widetilde{E}_z(k)|$, showing that the spectral weight is concentrated primarily on the forward-propagating ($k > 0$) branch. Vertical dotted lines mark the analytical dispersion estimate $k/k_0 \simeq 0.89$ for reference.}
\label{fig:single_cp_fft}
\end{figure}

To examine the spatial periodicity inside the uniform bulk plasma, Fig.~\ref{fig:single_cp_fft} shows the spatial Fourier transform $\widetilde{E}_y(k) =$ $\int_{18.4\,\mu\mathrm{m}}^{21.6\,\mu\mathrm{m}} E_y(x)\,e^{-ikx}\,dx$ together with the directional helical spectrum $|\widetilde{E}_y(k) + i\widetilde{E}_z(k)|$ at $t = 80.1\ \mathrm{fs}$, when the flat-top portion of the single CP pulse occupies the bulk region. Because the uniform bulk slab has a finite width of $3.2\ \mu\mathrm{m}$ ($4\lambda_0$), the bulk spectrum $|\widetilde{E}_y(k)|$ displays a broad maximum centered near $k/k_0 \approx 0.87$, which is reasonably consistent with the idealized analytical estimate $k/k_0 \simeq 0.88\text{--}0.89$. In addition, separating forward ($k > 0$) and backward ($k < 0$) wave components via $|\widetilde{E}_y(k) + i\widetilde{E}_z(k)|$ indicates that most of the spectral weight resides on the forward-propagating branch near $+k_0$, with a much smaller contribution on the backward-propagating side. Taken together with the field profiles in Fig.~\ref{fig:single_cp}, these diagnostics support the presence of a forward-propagating transverse mode inside the plasma bulk and provide a baseline reference for the counter-propagating case considered below.

\section{THEORY OF STANDING WAVE FORMATION FROM TWO COUNTER PROPAGATING WAVES FOR FULLY RELATIVISTIC CASE}
\label{sec:theory_standing_wave}

The theoretical analysis of standing-wave formation by the superposition of counter-propagating circularly polarized (CP) waves in an overdense unmagnetized plasma follows in line with the analysis provided by Sano \textit{et al.}~\cite{Sano2019}. However, whereas those studies considered whistler-wave interaction in an overdense magnetized plasma, here we examine relativistically transparent CP wave propagation in an unmagnetized plasma. We inject equal-frequency, counter-propagating CP waves with vacuum amplitude $a_0$ from opposite boundaries ($x_{\min}$ and $x_{\max}$). Both pulses are constructed with identical transverse component phases ($\hat{\mathbf{y}}$ with phase $0$ and $\hat{\mathbf{z}}$ with phase $\pi/2$) so that their electric field vectors rotate in the \emph{same} sense in the laboratory frame. In contrast to counter-rotating laboratory-frame pulses---whose superposition yields a spatially uniform intensity $|\mathbf{E}|^2$ with no static longitudinal ponderomotive force---co-rotating laboratory-frame CP waves share the same transverse polarization basis $(\hat{\mathbf{y}} + i\hat{\mathbf{z}})$ and produce a spatial intensity modulation $|\mathbf{E}|^2 \propto \cos^2(kx)$. The self-consistent electromagnetic fields and electron quiver velocity inside the plasma are given by
\begin{equation}
\mathbf{E}_\pm = \bar{E}_\pm \exp[i(\omega_0 t \mp kx)] (\hat{\mathbf{y}} + i\hat{\mathbf{z}}),
\label{eq:E_pm}
\end{equation}
\begin{equation}
\mathbf{H}_\pm = \mp i \bar{H}_\pm \exp[i(\omega_0 t \mp kx)] (\hat{\mathbf{y}} + i\hat{\mathbf{z}}),
\label{eq:H_pm}
\end{equation}
\begin{equation}
\mathbf{v}_\pm = i \bar{v}_\pm \exp[i(\omega_0 t \mp kx)] (\hat{\mathbf{y}} + i\hat{\mathbf{z}}).
\label{eq:v_pm}
\end{equation}

Here $\bar{H}_1 = N\bar{E}_1$ and $\bar{H}_2 = N\bar{E}_2$, where the subscripts $1$ and $2$ denote the forward ($+x$) and backward ($-x$) propagating waves, respectively. The transmitted waves have wavenumber $k = N k_0$ ($k_0 = \omega_0 / c$) and normalized field amplitude $\bar{a} \equiv e\bar{E}_i / (m_e c \omega_0) = 2a_0 / (N + 1)$ ($i = 1, 2$). Because the refractive index $N = \sqrt{\varepsilon(\bar{a})}$ depends on $\bar{a}$ itself, $N$ and $\bar{a}$ must be solved \emph{self-consistently} from $N = [1 - (\omega_p^2 / \omega_0^2)(1 + \bar{a}^2)^{-1/2}]^{1/2}$ and $\bar{a} = 2a_0 / (N + 1)$. The electron fluid obeys the longitudinal force-balance condition $E_x + (\mathbf{v} \times \mathbf{H})_x / c = 0$. Keeping the standing-wave part of  $(\mathbf{v}_1) \times (\mathbf{H}_2) + (\mathbf{v}_2) \times (\mathbf{H}_1)$  gives,
\begin{equation}
E_x(x) = -\frac{1}{c}(\bar{v}_1 \bar{H}_2 + \bar{v}_2 \bar{H}_1) \sin(2kx),
\label{eq:Ex_standing}
\end{equation}
where
\begin{equation}
\bar{v}_i = \frac{e\bar{E}_i}{m_e \omega_0 \gamma}, \qquad \gamma = (1 + \bar{a}^2)^{1/2},
\label{eq:v_quiver}
\end{equation}
is the relativistic transverse quiver velocity amplitude for a circularly polarized wave. Substituting $\bar{H}_i = N\bar{E}_i$ and $\bar{E}_1 = \bar{E}_2 = \frac{2a_0 m_e c \omega_0}{e(N + 1)}$ gives the fully relativistic, unmagnetized counterpart of the Sano \textit{et al.}~\cite{Sano2019} standing whistler-wave field:
\begin{equation}
\boxed{E_x(x) = -\frac{8 N a_0^2}{(N + 1)^2 \gamma} \frac{m_e c \omega_0}{e} \sin(2 N k_0 x).}
\label{eq:Ex_boxed}
\end{equation}

Here $\gamma = \left[1 + \left(\frac{2a_0}{N + 1}\right)^2\right]^{1/2}$, with $N$ and $\gamma$ fixed by the self-consistency condition above (a genuinely relativistic, nonperturbative feature in which $N$ is amplitude dependent). For our parameters ($a_0 = 5.0$, $\omega_p^2/\omega_0^2 = n_0/n_c = 1.10$), self-consistent solution yields $N \simeq 0.892$, $\bar{a} \simeq 5.29$, and $\gamma \simeq 5.38$. This static, $\lambda_w/2$-periodic electrostatic field ($\lambda_w = \lambda_0 / N$) is the unmagnetized analogue of the magnetized $E_x$ found by Sano \textit{et al.}~\cite{Sano2019}, it accelerates ions linearly via $\dot{v}_{xi} = Z e E_x / m_i$ until the ion trajectories steepen and break after $\int |v_{xi}|\,dt \sim \lambda_w / 8$, giving the scaling for the saturated (thermalized) ion temperature,
\begin{equation}
\frac{k_B T_i}{m_e c^2} \sim \frac{2\pi}{3} \frac{a_0^2 Z}{N(N + 1)^2 \gamma}.
\label{eq:Ti_scaling}
\end{equation}
In this fully relativistic, unmagnetized counterpart of Sano \textit{et al.}~\cite{Sano2019}, ion acceleration is driven purely by relativistic self-induced transparency of counter-propagating light rather than by whistler magnetization. This analysis demonstrates that standing-wave formation and collisionless ion acceleration are sustained in an unmagnetized plasma.

Having established analytically the possibility of standing-wave formation and ion acceleration in the unmagnetized relativistic plasma, we next examine how this mechanism develops in a self-consistent finite-pulse PIC system. The following sections analyze the propagation and overlap of the counter-propagating CP fields, the emergence of the longitudinal electrostatic field, and the resulting ion dynamics, including the formation of an energetic ion population.

\section{PIC SIMULATION: COUNTER CP WAVE PROPAGATION AND STANDING WAVE FORMATION}
\label{sec:counter_cp}

\begin{figure}[!htbp]
\centering
\textbf{(a)}\\[-2pt]
\includegraphics[width=\columnwidth]{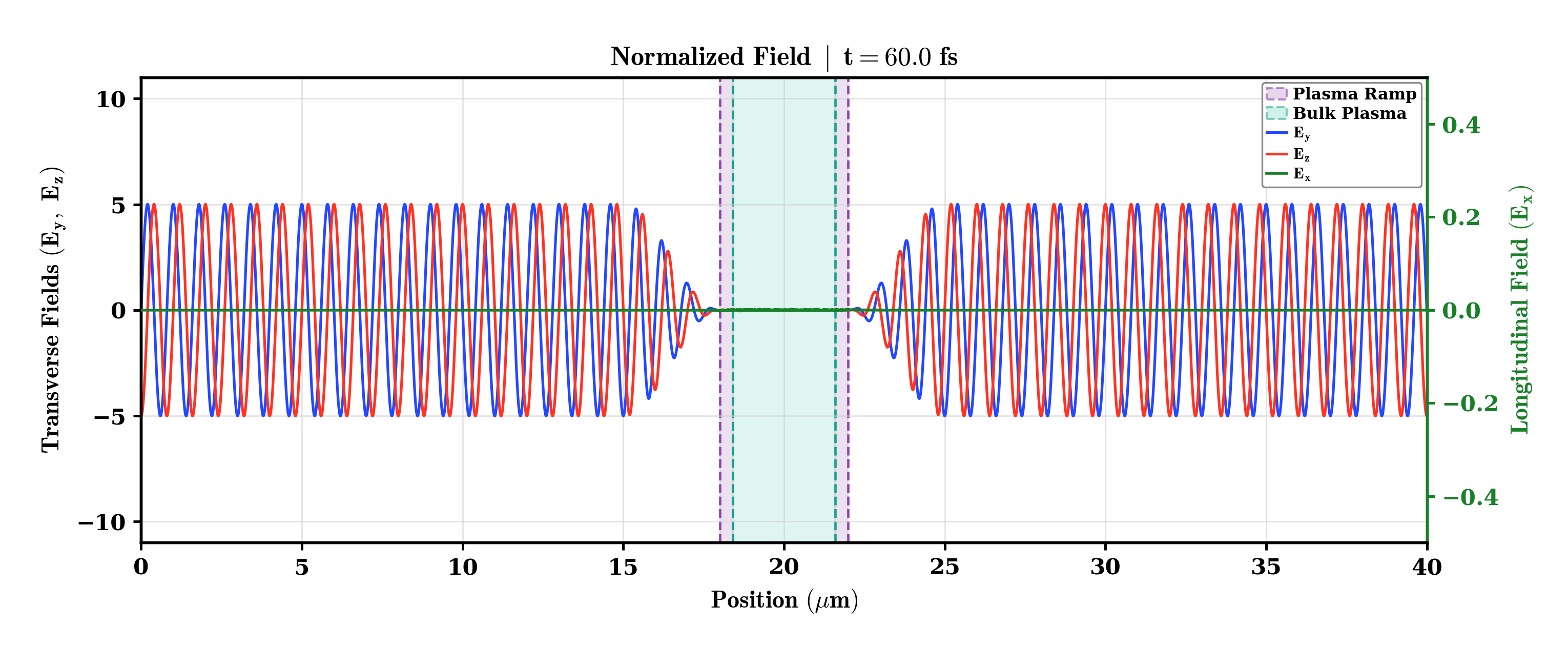}\\[3pt]
\textbf{(b)}\\[-2pt]
\includegraphics[width=\columnwidth]{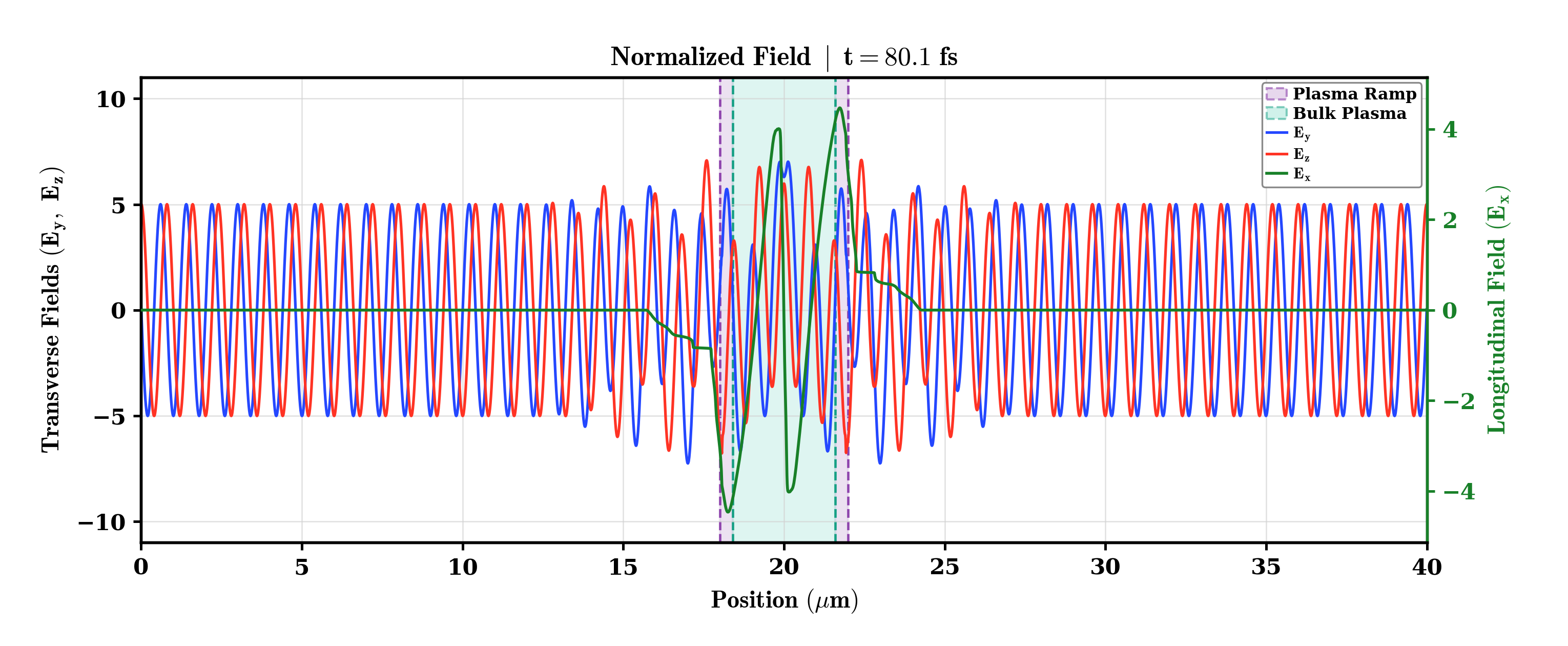}\\[3pt]
\textbf{(c)}\\[-2pt]
\includegraphics[width=\columnwidth]{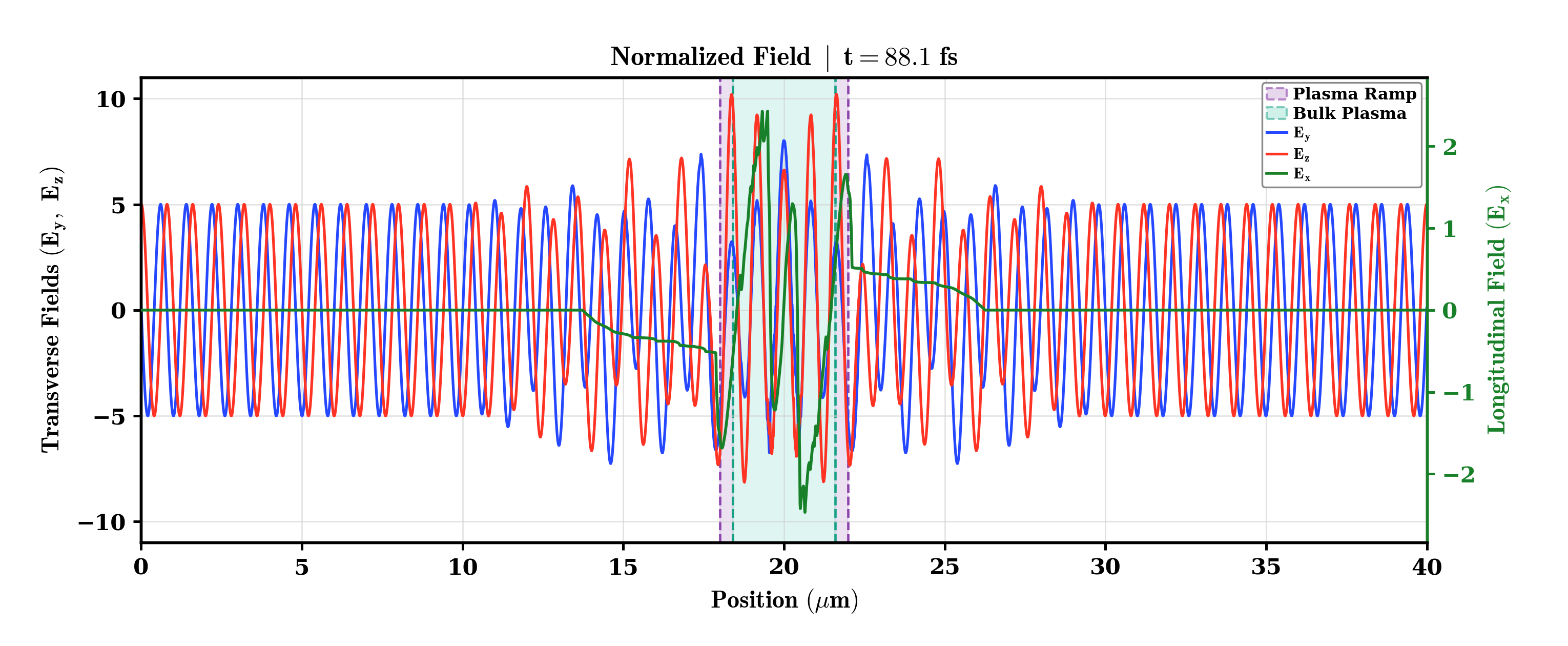}\\[3pt]
\textbf{(d)}\\[-2pt]
\includegraphics[width=\columnwidth]{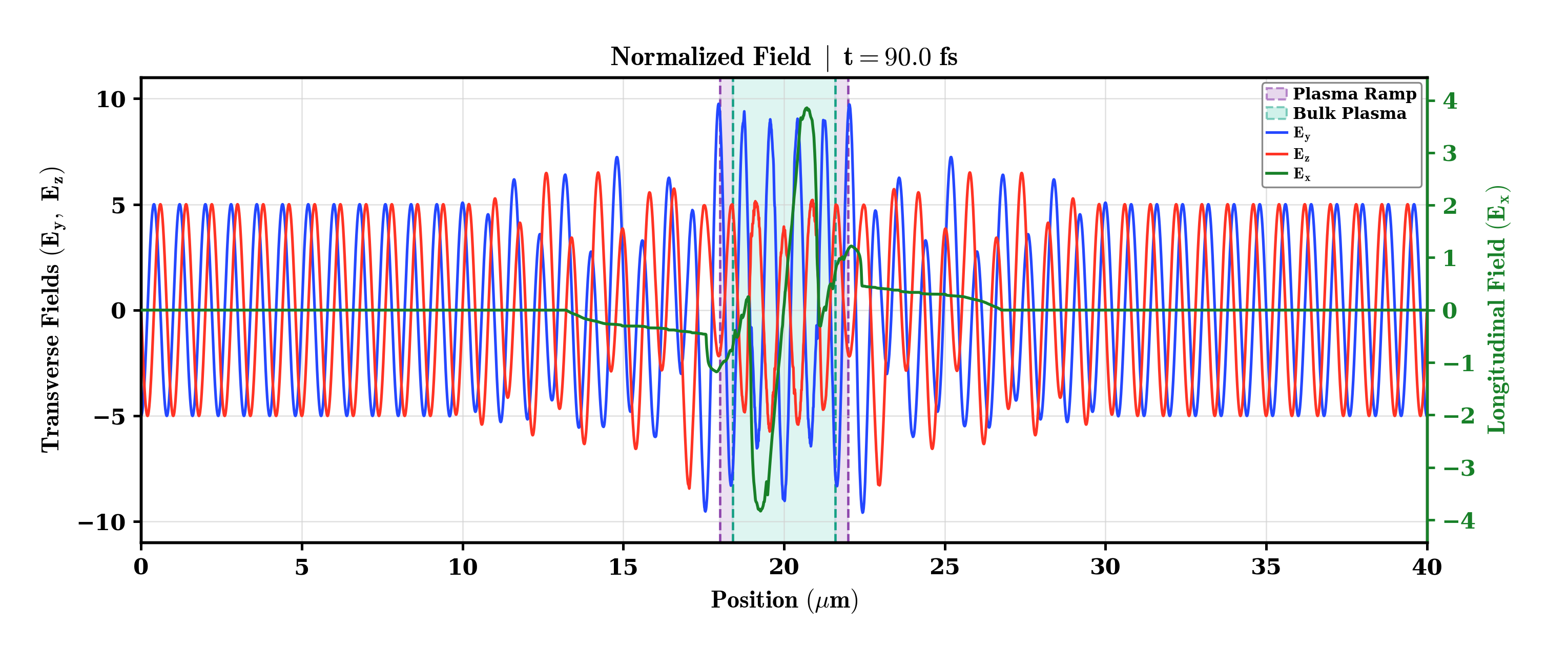}
\caption{Spatial profiles of the transverse electric field components $E_y$ (blue) and
$E_z$ (red) and of the longitudinal electrostatic field $E_x$ (green), normalized to
$E_{\mathrm{rel}} = m_e c\,\omega_0/e = E_0/a_0$, during the interaction of the two
counter-propagating circularly polarized pulses ($a_0 = 5$, $\lambda_0 = 0.8\,\mu\mathrm{m}$,
$n_0 = 1.1\,n_c$) at (a) $t = 60.0$~fs ($\omega_0 t \approx 0$), (b) $t = 80.1$~fs
($\omega_0 t \approx 47$), (c) $t = 88.1$~fs ($\omega_0 t \approx 66$) and
(d) $t = 90.0$~fs ($\omega_0 t \approx 70$). The purple and teal shaded regions mark
the $0.4\,\mu\mathrm{m}$ linear density ramps and the $3.2\,\mu\mathrm{m}$ uniform
plasma, respectively.}
\label{fig:counter_cp}
\end{figure}

One-dimensional PIC simulations have been performed to describe the formation of standing wave by the superposition of counter-propagating electromagnetic waves in a dense plasma slab. In accordance with Eqs.~(\ref{eq:E_pm})--(\ref{eq:v_pm}), both lasers are injected at $x_{\min} = 0$ and $x_{\max} = 40.0\ \mu\mathrm{m}$ with identical vacuum field amplitudes $E_0 = a_0 m_e c \omega_0 / e \simeq 2.01 \times 10^{13}\ \mathrm{V\,m^{-1}}$ ($a_0 = 5.0$) and temporal envelopes ($10\ \mathrm{fs}$ $\sin^2$ rise, $150\ \mathrm{fs}$ flat-top, and $10\ \mathrm{fs}$ $\cos^2$ fall), ensuring co-rotating transverse electric fields in the laboratory frame. Figure~\ref{fig:counter_cp} presents the spatial evolution of the normalized transverse electric field components ($E_y$ in blue, $E_z$ in red) and the normalized longitudinal electrostatic field ($E_x$ in green) during the interaction, where all field components in Fig.~\ref{fig:counter_cp} are normalized to $E_{\mathrm{rel}} = m_e c \omega_0 / e = E_0 / a_0 \simeq 4.01 \times 10^{12}\ \mathrm{V\,m^{-1}}$ so that each incident vacuum pulse has a normalized amplitude of $5.0$.

Figure~\ref{fig:counter_cp}(a), corresponding to $t = 60.0\ \mathrm{fs}$, shows both CP laser pulses propagating symmetrically through the vacuum regions ($x < 18.0\ \mu\mathrm{m}$ and $x > 22.0\ \mu\mathrm{m}$) from opposite boundaries toward the central plasma target. At this stage, the rising fronts of the flat-top pulses have just reached the outer edges of the $0.4\ \mu\mathrm{m}$ linear density ramps ($x = 18.0\ \mu\mathrm{m}$ and $x = 22.0\ \mu\mathrm{m}$), while the uniform bulk plasma ($18.4 \le x \le 21.6\ \mu\mathrm{m}$) remains unperturbed with zero longitudinal electrostatic field ($E_x \approx 0$).

As the interaction evolves, Figs.~\ref{fig:counter_cp}(b)--\ref{fig:counter_cp}(d) ($t = 80.1$, $88.1$, and $90.0\ \mathrm{fs}$) show that both laser pulses penetrate across the density ramps and overlap throughout the entire bulk plasma region. The coexistence of counter-propagating transverse CP fields with the same laboratory-frame rotation sense establishes a standing-wave pattern whose transverse antinodes reach normalized amplitudes of $|E_{y,z}| / E_{\mathrm{rel}} \simeq 7\text{--}10$ ($|E_{y,z}| / E_0 \simeq 1.4\text{--}2.0$) inside the slab, accompanied by the rapid growth of a coherent, bipolar longitudinal electrostatic field $E_x$ throughout the overlap region. This longitudinal field is absent during the initial vacuum propagation stage [Fig.~\ref{fig:counter_cp}(a)] and is generated self-consistently by the ponderomotive force $-(\mathbf{v}_e \times \mathbf{B})_x$ of the overlaping pulses which drives electron charge seperation during standing wave formation. Across the flat-top overlap window ($t = 80.1\text{--}90.0\ \mathrm{fs}$), the PIC simulation yields a peak normalized longitudinal field of $|E_x| / E_{\mathrm{rel}} \simeq 4.4\text{--}4.5$ ($|E_x| / E_0 \simeq 0.88\text{--}0.90$), corresponding to a longitudinal electric field of $E_x \simeq (1.77\text{--}1.81) \times 10^{13}\ \mathrm{V\,m^{-1}}$. For the same plasma and laser parameters ($a_0 = 5.0$, $n_0/n_c = 1.10$, $N \simeq 0.892$, $\gamma \simeq 5.38$), the analytical model in Eq.~(\ref{eq:Ex_boxed}) gives a theoretical peak longitudinal electric field of $E_{x,\mathrm{th}} \simeq 3.72 \times 10^{13}\ \mathrm{V\,m^{-1}}$ ($|E_{x,\mathrm{th}}| / E_{\mathrm{rel}} \simeq 9.26$, or $|E_{x,\mathrm{th}}| / E_0 \simeq 1.85$).

The PIC field is therefore of the same order as the analytical estimate, reaching about half of it. The analytical expression represents an idealized steady-state fluid response with uniform plasma density and should be regarded as an upper estimate, whereas the PIC field evolves self-consistently with electron density cavitation at the standing-wave antinodes, finite target thickness ($5\lambda_0$), and kinetic particle dynamics. The difference in peak amplitude therefore reflects the distinction between the uniform-density analytical approximation and the fully kinetic, self-consistent plasma evolution. The emergence of this strong longitudinal electrostatic field signifies efficient coupling of electromagnetic energy into the plasma and provides the principal mechanism responsible for the subsequent ion acceleration and ion heating discussed in the following sections.

\section{ION PHASE-SPACE DYNAMICS, LOCALIZED HEATING, AND ENERGY CONVERSION}
\label{sec:ion_heating}

Having established the formation of a electromagnetic standing wave and a coherent longitudinal electrostatic response inside the relativistically transparent plasma slab, we now examine how this space-charge field transfers energy to the ions.

\subsection{Ion phase-space evolution}
\label{sec:phase_space}

\begin{figure}[H]
\centering
\includegraphics[width=\textwidth, height=10cm]{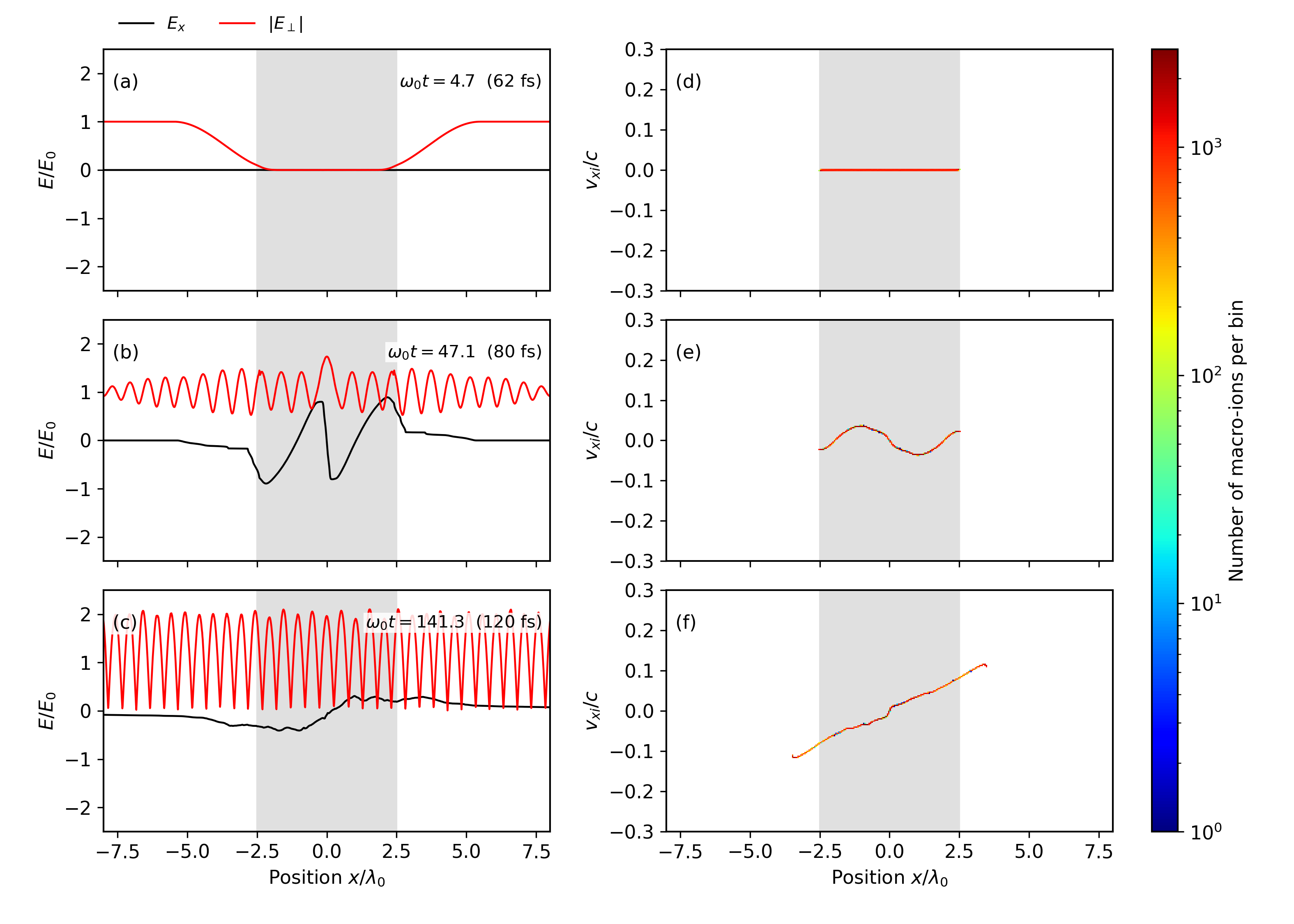}
\begin{minipage}{\textwidth}
\caption{Time evolution of the electric fields and ion phase space during the interaction of the counter-propagating CP pulses ($a_0=5.0$, $\lambda_0=0.8\,\mu\mathrm{m}$, $n_0=1.1n_c$). (a)–(c) Longitudinal electric-field component ($E_x$, black) and transverse electric-field magnitude ($|E_\perp|=\sqrt{E_y^2+E_z^2}$, red), normalized to the reference electric-field amplitude of one incident pulse, $E_0=a_0m_ec\omega_0/e$, at $\omega_0t=4.7$, $47.1$, and $141.3$, corresponding to $t=62$, $80$, and $120$ fs, respectively. Here, $\omega_0 t = 0$ corresponds to the time when the injected pulses reach the slab surfaces ($t = 60$~fs). (d)–(f) Corresponding ion phase-space distributions $(x,v_{xi}/c)$, the colour scale represents the number of macro-ions per bin on a logarithmic scale. The position $x$ is measured from the centre of the initial plasma slab, and the grey band ($|x|\leq2.5\lambda_0$) marks the initial $4.0\,\mu\mathrm{m}$ ($5\lambda_0$) plasma slab.}
\label{fig:phase_space}
\end{minipage}
\end{figure}

 Figure~\ref{fig:phase_space} illustrates the time evolution of the longitudinal electric-field component $E_x$ and the transverse electric-field magnitude $|E_\perp| = \sqrt{E_y^2 + E_z^2}$, both normalized to the reference electric-field amplitude of one incident pulse, $E_0 = a_0 m_e c \omega_0 / e$, alongside the corresponding ion phase-space distributions $(x, v_{xi}/c)$ during counter-propagating circularly polarized (CP) laser. Here, the position $x$ is measured from the centre of the initial plasma slab, the grey band ($|x| \le 2.5\lambda_0$) marks the initial $4.0\,\mu\mathrm{m}$ ($5\lambda_0$) plasma slab, and $t = 0$ ($\omega_0 t = 0$) is defined as the time when the injected pulses reach the slab surfaces (corresponding to $60\ \mathrm{fs}$ after injection at the simulation boundaries).

At $\omega_0 t = 4.7$ ($t = 62\ \mathrm{fs}$), the rising edges of the two CP pulses fill the vacuum regions on either side and have just reached the slab surfaces. The transverse field $|E_\perp|/E_0$ climbs from zero near the slab boundaries to its flat-top value of unity farther out, and it has entered only the outermost layer of the plasma. The longitudinal field is zero everywhere ($E_x = 0$), and the ions remain cold and stationary at $v_{xi}/c \approx 0$ [Figs.~\ref{fig:phase_space}(a) and~\ref{fig:phase_space}(d)]. Once the flat-top pulses penetrate and overlap across the slab at $\omega_0 t = 47.1$ ($t = 80\ \mathrm{fs}$), the transverse field $|E_\perp|/E_0$ establishes a regular standing-wave modulation throughout the plasma, driving a strong, coherent longitudinal electrostatic field $E_x/E_0$ of peak amplitude $\simeq 0.8\text{--}0.9$ [Fig.~\ref{fig:phase_space}(b)]. In response to this standing-wave space-charge field, the ions acquire a pronounced spatial velocity modulation inside the slab, reaching $|v_{xi}|/c \simeq 0.036$ with inward acceleration toward the slab centre ($x = 0$) accompanied by outward acceleration near the slab boundaries [Fig.~\ref{fig:phase_space}(e)].As the interaction proceeds to $\omega_0 t = 141.3$ ($t = 120\ \mathrm{fs}$), the standing-wave envelope $|E_\perp|/E_0$ reaches its full vacuum-overlap modulation ($0 \le |E_\perp|/E_0 \le 2.0$), while the longitudinal field relaxes to $|E_x|/E_0 \lesssim 0.35$ as electron charge separation equilibrates and the plasma slab expands [Fig.~\ref{fig:phase_space}(c)]. Simultaneously, the initial oscillatory ion velocity profile reverses direction and reorganizes into a monotonic, nearly linear velocity ramp ($v_{xi}/c \propto x$) with residual standing-wave modulations, extending across $|x| \lesssim 3.8\lambda_0$ with peak speeds $|v_{xi}|/c \simeq 0.11$ [Fig.~\ref{fig:phase_space}(f)].

\onecolumngrid
\twocolumngrid

\begin{figure}[H]
\centering
\includegraphics[width=\textwidth, height=10cm]{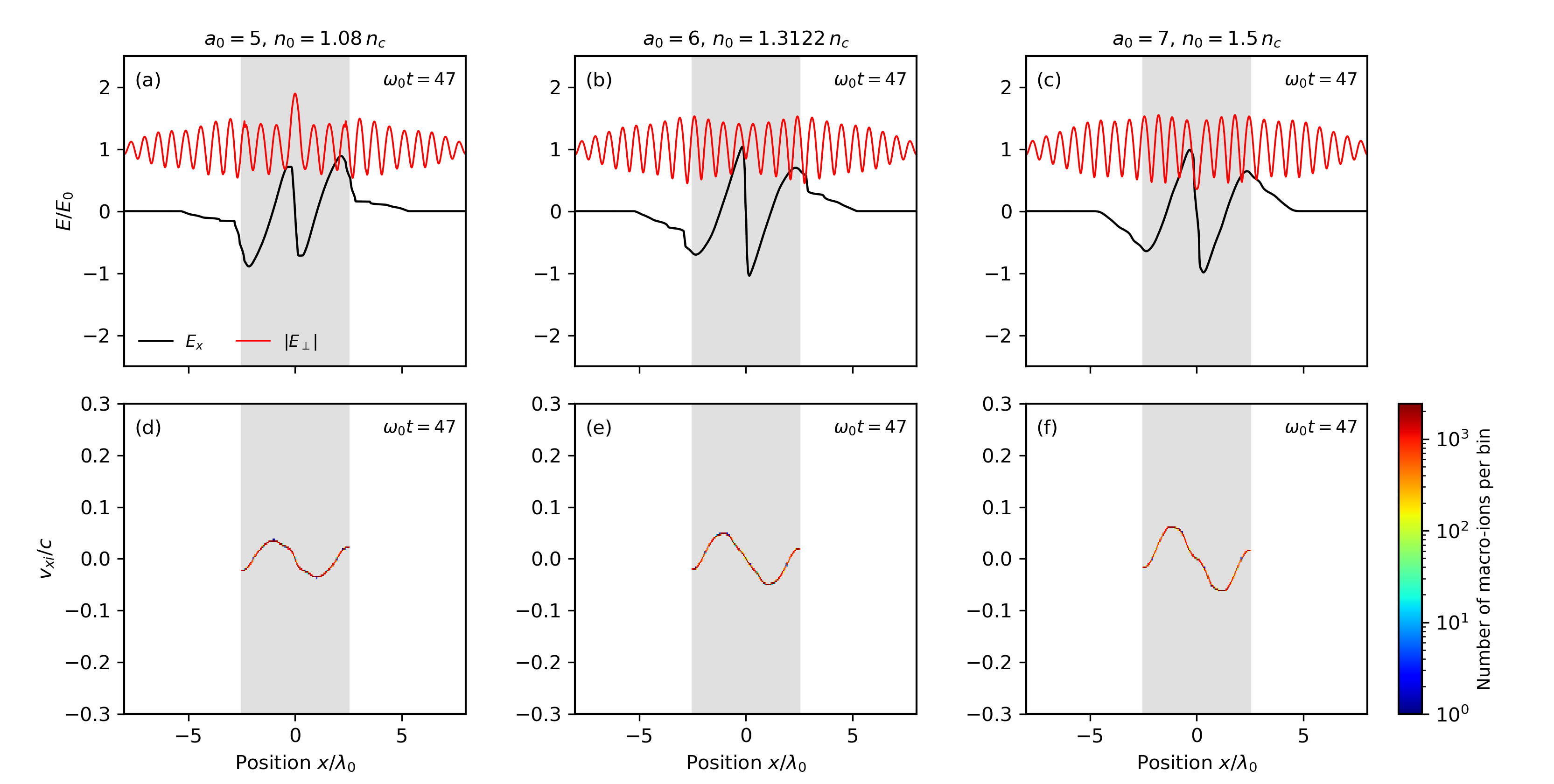}
\begin{minipage}{\textwidth}
  \caption{Fields and ion phase space at $t = 80$~fs ($\omega_0 t \approx 47$), the
  stage shown in [Figs.~\ref{fig:phase_space}(b) and (e)] for the reference run, for
  (a), $a_0 = 5$, $n_0 = 1.08\,n_c$,
  (b), $a_0 = 6$, $n_0 = 1.3122\,n_c$ and
  (c), $a_0 = 7$, $n_0 = 1.5\,n_c$.
  (a)--(c) Longitudinal field $E_x$ (black) and transverse field amplitude
  $|E_\perp|$ (red), each normalized to the respective $E_0 = a_0 m_e c\,\omega_0/e$.
  (d)--(f) Ion phase space $(x,\,v_{xi}/c)$, the color scale gives the number of
  macro-ions per bin (logarithmic). The axes are the same as in Fig.~1, and the gray
  band marks the initial slab}
  \label{fig:scaling}
\end{minipage}
\end{figure}

The phase-space evolution in Fig.~\ref{fig:phase_space} is not restricted to the reference parameters. Figure~\ref{fig:scaling} shows the same stage ($t = 80$~fs) for three further combinations of $a_0$ and $n_0$, in which the plasma density is increased together with the relativistic factor $\gamma_0 = (1+a_0^2)^{1/2}$, so that every slab stays relativistically transparent. In all three cases the modulated transverse field, the bipolar longitudinal field and the corresponding velocity modulation of the ions are recovered, consistent with the relativistic similarity of laser--plasma interactions. These results indicate that the standing-wave formation and the associated ion response can be obtained over a range of laser intensities, provided that the target density is scaled with the relativistic factor $\gamma_0$.

\onecolumngrid
\twocolumngrid

\subsection{Formation of converging ion streams}
\label{sec:entry}

\begin{figure}[H]
\centering
\includegraphics[width=\textwidth, height=5cm]{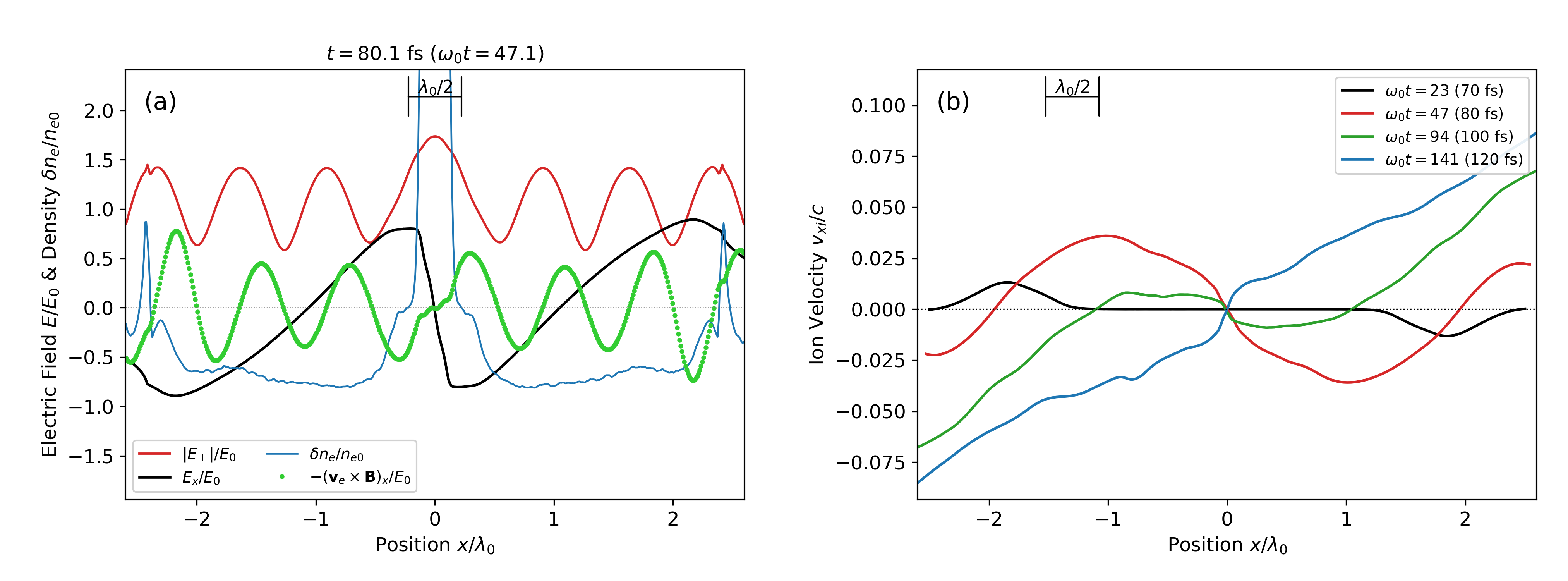}
\begin{minipage}{\textwidth}
\caption{(a) Magnified spatial profiles across the target slab ($|x|/\lambda_0 \le 2.5$) at $t = 80.1\ \mathrm{fs}$ ($\omega_0 t = 47.1$) showing the transverse standing-wave envelope $|E_\perp|/E_0$ (red), longitudinal electrostatic field $E_x/E_0$ (black), electron density perturbation $\delta n_e / n_{e0}$ (blue), and longitudinal ponderomotive field $-(\mathbf{v}_e \times \mathbf{B})_x / E_0$ (green dots), with the $\lambda_0/2$ standing-wave periodicity indicated. (b) Temporal evolution of the ion longitudinal velocity profile $v_{xi}/c$ inside $|x|/\lambda_0 \le 2.5$ at $\omega_0 t = 23$ ($70\ \mathrm{fs}$, black), $47$ ($80\ \mathrm{fs}$, red), $94$ ($100\ \mathrm{fs}$, green), and $141$ ($120\ \mathrm{fs}$, blue), illustrating inward acceleration, turnaround, and outward target expansion.}
\label{fig:zoom_dynamics}
\end{minipage}
\end{figure}

To resolve the microscopic coupling between the standing-wave ponderomotive force and ion acceleration inside the target, Fig.~\ref{fig:zoom_dynamics} presents a magnified view across the initial slab width ($|x|/\lambda_0 \le 2.5$). Figure~\ref{fig:zoom_dynamics}(a) displays the spatial profiles of $|E_\perp|/E_0$, $E_x/E_0$, the normalized electron density perturbation $\delta n_e / n_{e0} = (n_e - n_{e0})/n_{e0}$, and the normalized longitudinal ponderomotive field $-(\mathbf{v}_e \times \mathbf{B})_x / E_0$ during standing-wave formation at $t = 80.1\ \mathrm{fs}$ ($\omega_0 t = 47.1$). The standing-wave transverse envelope $|E_\perp|/E_0$ exhibits regular spatial oscillations with periodicity $\lambda_0/2$ across the bulk plasma, driving an oscillatory ponderomotive force $-(\mathbf{v}_e \times \mathbf{B})_x / E_0$ of amplitude $\simeq 0.5\text{--}0.8$ at the same $\lambda_0/2$ scale. This ponderomotive pressure expels electrons from the high-field regions, producing deep electron density depletion ($\delta n_e / n_{e0} \simeq -0.7\text{--}-0.8$) across the bulk interior while piling up a sharp, localized electron density spike ($\delta n_e / n_{e0} > 2.4$) at the central node ($x/\lambda_0 = 0$). The resulting charge separation establishes a large-scale bipolar electrostatic field $E_x/E_0$ that reverses across $x/\lambda_0 = 0$ (from $+0.80$ to $-0.80$) and varies nearly linearly toward the target boundaries ($|E_x|/E_0 \simeq 0.90$ at $x/\lambda_0 \approx \pm 2.2$).

The corresponding evolution of the ion longitudinal velocity profile $v_{xi}/c$ across $|x|/\lambda_0 \le 2.5$ is shown in Fig.~\ref{fig:zoom_dynamics}(b) at four successive times ($\omega_0 t = 23$, $47$, $94$, and $141$, corresponding to $t = 70$, $80$, $100$, and $120\ \mathrm{fs}$). At $\omega_0 t = 23$ ($70\ \mathrm{fs}$), shortly after the counter-propagating fronts meet at the target center, inward acceleration begins near the density ramps ($|v_{xi}|/c \simeq 0.013$ around $x/\lambda_0 \approx \pm 1.9$) while the central core remains undisturbed. By $\omega_0 t = 47$ ($80\ \mathrm{fs}$), the bipolar electrostatic field in Fig.~\ref{fig:zoom_dynamics}(a) accelerates bulk ions symmetrically inward toward $x/\lambda_0 = 0$, reaching peak inward velocities of $v_{xi}/c \simeq +0.036$ at $x/\lambda_0 \approx -1.0$ and $-0.036$ at $x/\lambda_0 \approx +1.0$, while ions in the outer density ramps are accelerated outward to $|v_{xi}|/c \simeq 0.022$. At $\omega_0 t = 94$ ($100\ \mathrm{fs}$), the inward-streaming ions have decelerated to $|v_{xi}|/c \simeq 0.008$ in the central region, while outward acceleration takes over across the outer half of the slab ($|v_{xi}|/c \simeq 0.065$ at $x/\lambda_0 = \pm 2.5$). By $\omega_0 t = 141$ ($120\ \mathrm{fs}$), the entire ion population has reversed direction into an outward flow reaching $|v_{xi}|/c \simeq 0.08$ at $x/\lambda_0 = \pm 2.5$, with a steep velocity jump across $x = 0$ that marks the central stagnation layer.

\onecolumngrid
\twocolumngrid

\subsection{Localized ion heating at the stagnation layer}
\label{sec:local_heating}

The two ion streams driven toward the slab center during the entry stage converge at $x \approx 0$, where they
form a thin stagnation layer. The state of the ions in this layer is characterized by the local longitudinal
velocity distribution, evaluated in narrow spatial bins after removing the local flow, i.e., the mean velocity
and the linear velocity gradient within each bin, $u = v_x - \langle v_x \rangle - b\,(x - \langle x \rangle)$.
The corresponding local longitudinal ion temperature is $T = m_i \langle u^2 \rangle$.

\begin{figure}[H]
\centering
\includegraphics[width=\textwidth]{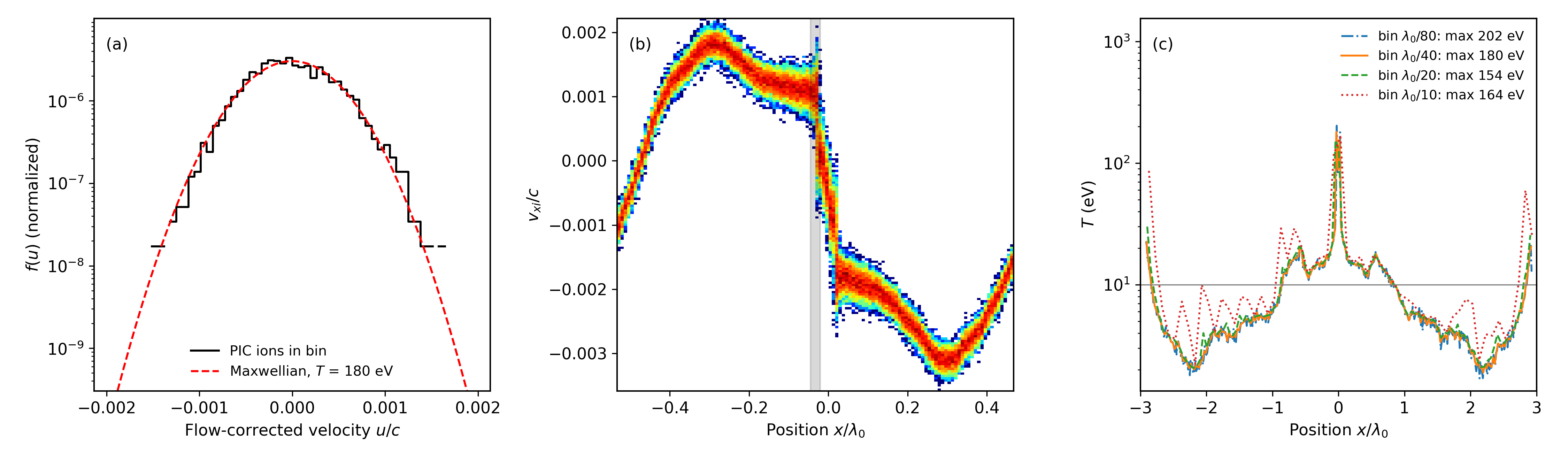}
\begin{minipage}{\textwidth}
\caption{Local ion heating in the stagnation layer of the converging ion streams at $t = 104\ \mathrm{fs}$
($\omega_0 t \simeq 103.7$). (a) Distribution of the flow-corrected longitudinal ion velocity
$u = v_x - \langle v_x \rangle - b\,(x - \langle x \rangle)$ in a bin of width $\lambda_0/40$ at
$x = -0.03\lambda_0$ (black solid), together with a Maxwellian of the same temperature,
$T = 180\ \mathrm{eV}$ (red dashed); the bimodality coefficient is $\mathrm{BC} = 0.35$.
(b) Ion phase space ($x/\lambda_0$, $v_{xi}/c$) near the slab center; the gray band marks the bin analyzed
in (a). (c) Local longitudinal ion temperature $T$ for bin widths $\lambda_0/80$, $\lambda_0/40$,
$\lambda_0/20$ and $\lambda_0/10$; the horizontal line marks the initial ion temperature of $10\ \mathrm{eV}$.
The rise of $T$ near $|x| \approx 2.9\lambda_0$ comes from the expanding ion front at the plasma edge.}
\label{fig:local_bin_dist}
\end{minipage}
\end{figure}

Figure~\ref{fig:local_bin_dist}(a) shows the distribution $f(u)$ at $t = 104\ \mathrm{fs}$
($\omega_0 t \simeq 103.7$) in a bin of width $\lambda_0/40$ located at $x = -0.03\lambda_0$, marked by the gray
band in the phase space of Fig.~\ref{fig:local_bin_dist}(b). The ions in the stagnation layer form a single,
smooth peak that closely follows a Maxwellian with $T \simeq 180\ \mathrm{eV}$ over almost two decades. The
bimodality coefficient is $\mathrm{BC} = 0.35$, below the value $5/9$ above which a distribution is regarded as
bimodal~\cite{Pfister2013}. Instead of passing through the center as two separate beams, the converging ions are
thus redistributed into a single broadened, Maxwellian-like velocity distribution.

The temperature profiles in Fig.~\ref{fig:local_bin_dist}(c) show that the heating is confined to a narrow layer
at the slab center. The peak temperature remains within $154$--$202\ \mathrm{eV}$ for bin widths between
$\lambda_0/80$ and $\lambda_0/10$, about an order of magnitude above the initial ion temperature of
$10\ \mathrm{eV}$ and the surrounding plasma ($\lesssim 20\ \mathrm{eV}$). At this stage, the counter-propagating
geometry thus produces two distinct ion populations: a locally heated population in the stagnation layer, where
the two ion streams converge, and the multi-MeV ions accelerated outward.

\onecolumngrid
\twocolumngrid

\subsection{Laser-to-particle energy conversion and final energy spectra}
\label{sec:energy}
\begin{figure}[H]
\centering
\includegraphics[width=\textwidth]{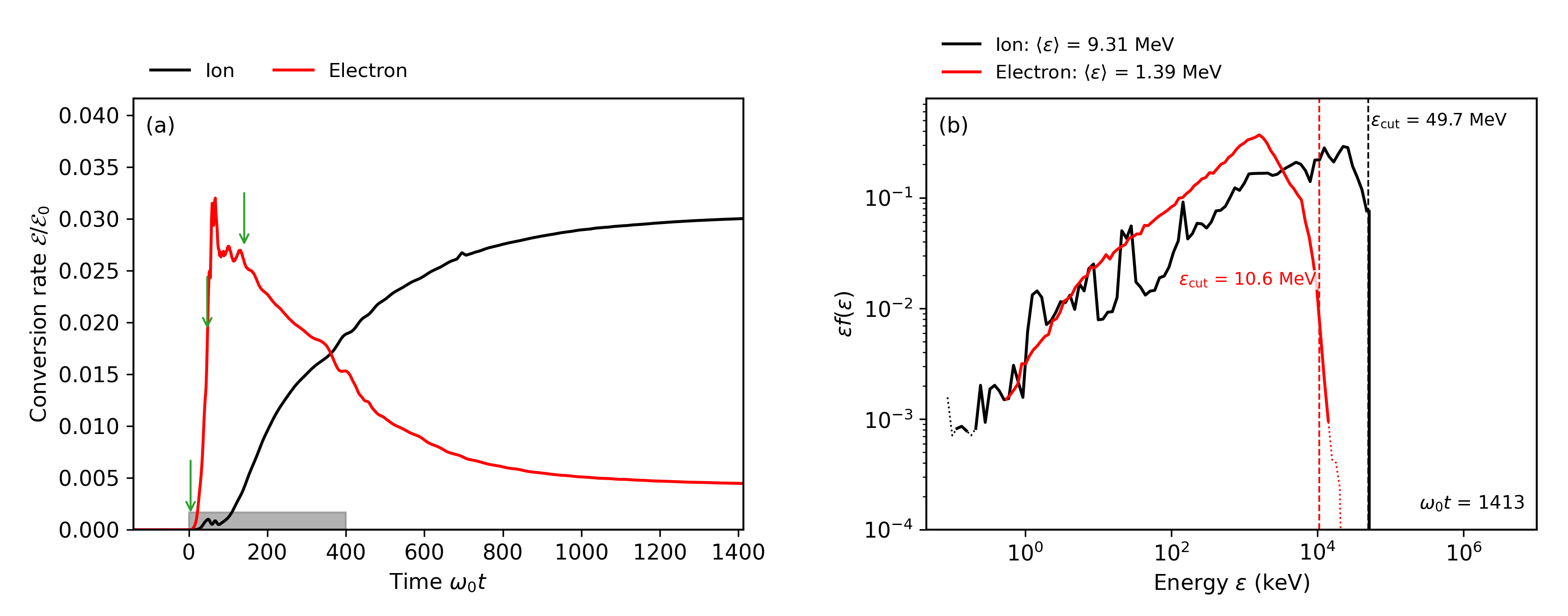}
\begin{minipage}{\textwidth}
\caption{(a) Kinetic energy of ions (black) and electrons (red), normalized to the injected laser energy
$\mathcal{E}_0$ of both pulses, including the particles that leave the simulation box. The gray bar
($0 \le \omega_0 t \le 400$) marks the $170\ \mathrm{fs}$ pulse duration at the slab ($\omega_0 t = 0$ at
$t = 60\ \mathrm{fs}$), and the green arrows mark the times of Fig.~\ref{fig:phase_space}. (b) Energy-weighted
spectra $\varepsilon f(\varepsilon)$ of ions ($\langle\varepsilon_i\rangle = 9.31\ \mathrm{MeV}$,
$\varepsilon_{\mathrm{cut},i} = 49.7\ \mathrm{MeV}$) and electrons ($\langle\varepsilon_e\rangle = 1.39\ \mathrm{MeV}$,
$\varepsilon_{\mathrm{cut},e} = 10.6\ \mathrm{MeV}$) at $t = 660\ \mathrm{fs}$, including the particles that left
the box. Dotted lines: bins with fewer than 20 macro-particles, dashed vertical lines: cutoff energies, exceeded by
$0.1\%$ of the particles.}
\label{fig:energy_spectra}
\end{minipage}
\end{figure}

Figure~\ref{fig:energy_spectra} shows the kinetic energy of all electrons (red) and ions (black),
normalized to the injected energy $\mathcal{E}_0$ of both pulses, over the full
simulation ($660$~fs, $\omega_0 t \le 1413$), the gray bar marks the $170$~fs pulse
duration at the slab and the green arrows mark the times of Fig.~\ref{fig:phase_space}. The electron
energy rises sharply as the standing wave forms in the overlap region, reaching
$\mathcal{E}_e/\mathcal{E}_0 \simeq 3.2\%$ at $\omega_0 t \approx 70$
($t \approx 90$~fs). The ion energy grows steadily under the longitudinal space-charge
field of the standing-wave region, overtakes the electron energy at
$\omega_0 t \approx 365$ ($t \approx 215$~fs, $\simeq 1.75\%$ each) and saturates at
$\mathcal{E}_i/\mathcal{E}_0 \simeq 3.0\%$, while the electrons retain $\simeq 0.46\%$.

The final energy-weighted spectra $\varepsilon f(\varepsilon)$ at $t = 660$~fs
(normalized to $\int f\,d\varepsilon = 1$) are shown in Fig.~\ref{fig:energy_spectra}(b). The electron
spectrum peaks near $2$~MeV, with $\langle \varepsilon_e \rangle = 1.39$~MeV and
$\varepsilon_{\mathrm{cut},e} = 10.6$~MeV. The ion spectrum shows a broad plateau from
a few MeV to about $40$~MeV, with $\langle \varepsilon_i \rangle = 9.31$~MeV and a
sharp cutoff at $\varepsilon_{\mathrm{cut},i} = 49.7$~MeV, characteristic of ions
accelerated by a quasi-static longitudinal field. The mean ion energy is about $6.7$
times the mean electron energy, and at late times the ions hold most of the energy
absorbed from the laser.

\onecolumngrid
\twocolumngrid

\subsection{Particle-resolved validation of longitudinal electrostatic work}
The connection between the longitudinal electric field $E_x$ and the ion
energization is evaluated by tracking individual ions with their persistent
particle identifiers. For each tracked ion $i$, the cumulative work done by the
longitudinal field,
\begin{equation}
  W_{x,i}(t) = Ze \int_{t_0}^{t} E_x\!\left[x_i(t'),t'\right] v_{x,i}(t')\,dt' ,
  \label{eq:work}
\end{equation}
is integrated along its trajectory from $t_0 = 62$~fs to $t = 320$~fs
($\omega_0 t \simeq 4.7$ to $612$) and compared with the gain of its longitudinal
kinetic energy, $\Delta K_{x,i}(t) = K_{x,i}(t) - K_{x,i}(t_0)$, and of its total
kinetic energy, $\Delta K_{\mathrm{total},i}(t)$. Between particle outputs
(every $2$~fs), the ion position and velocity are interpolated linearly, and $E_x$
is taken from the field outputs every $0.667$~fs.

\begin{figure}[H]
\centering
\includegraphics[width=\textwidth, height=10cm]{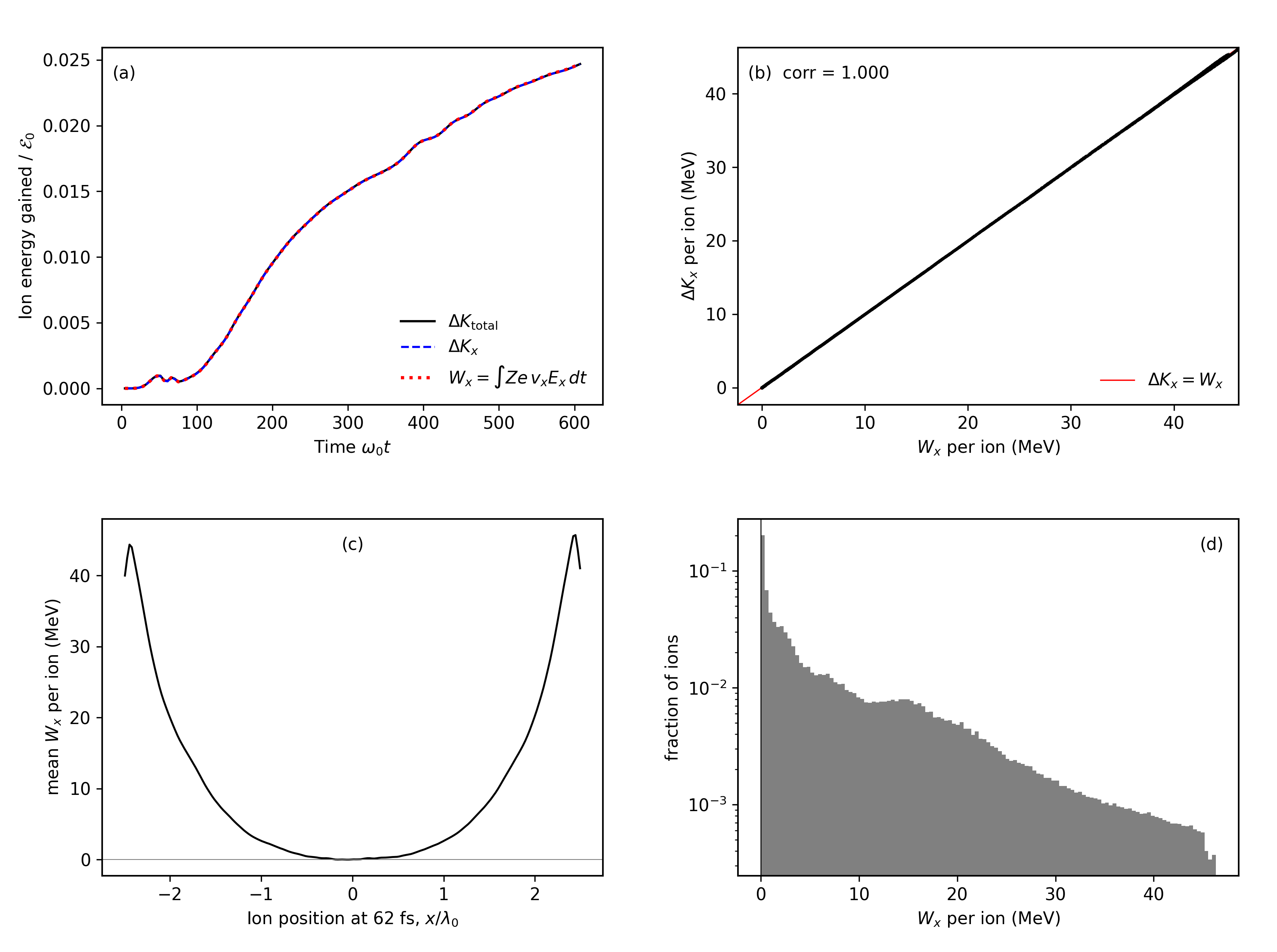}
\begin{minipage}{\textwidth}
\caption{Particle-resolved validation of the ion energization by the longitudinal electric field
($t_0 = 50\ \mathrm{fs}$ to $t = 320\ \mathrm{fs}$). (a) Time evolution of the total ion kinetic-energy gain
$\Delta K_{\mathrm{total}}$, the longitudinal kinetic-energy gain $\Delta K_x$, and the cumulative work of the
longitudinal field $W_x$, summed over all tracked ions and normalized to $\mathcal{E}_0$. (b) Longitudinal energy
gain $\Delta K_x$ versus work $W_x$ for individual ions at $t = 320\ \mathrm{fs}$ (correlation coefficient $1.000$),
the red line is $\Delta K_x = W_x$. (c) Mean work per ion as a function of the ion position at $t = 50\ \mathrm{fs}$.
(d) Distribution of the work per ion.}
\label{fig:ion_work}
\end{minipage}
\end{figure}

As shown in Fig.~\ref{fig:ion_work}(a), the longitudinal work summed over all tracked ions,
$W_x(t)$, coincides with both $\Delta K_x(t)$ and $\Delta K_{\mathrm{total}}(t)$ over
the whole tracking window, reaching $\Delta K_{\mathrm{total}}/\mathcal{E}_0 \simeq
0.025$ at $\omega_0 t \approx 600$. The ion energy gain therefore arises entirely
from the work of the longitudinal electric field, with negligible net contribution
from the transverse fields. Fig.~\ref{fig:ion_work}(b) compares $\Delta K_{x,i}$ with $W_{x,i}$ for
individual ions at $t = 320$~fs: all ions lie on the line
$\Delta K_{x,i} = W_{x,i}$, with a correlation coefficient of $1.000$ over the full
range up to ${\sim}46$~MeV, the ions continue to gain energy after this window,
reaching the cutoff of $49.7$~MeV in Fig.~\ref{fig:energy_spectra}(b). The mean work per ion as a function
of the ion position at $t_0$ [Fig.~\ref{fig:ion_work}(c)] shows that ions near the slab center gain directed energy and remain in the stagnation layer where the localized
heating develops, whereas ions near the outer edges of the slab
($|x| \approx 2.4\lambda_0$) are accelerated outward over a longer time and gain up
to ${\sim}45$~MeV. Accordingly, the distribution of the work per ion
[Fig.~\ref{fig:ion_work}(d)] consists of a dominant low-energy core near $W_x \approx 0$ and a
continuous tail extending to ${\sim}46$~MeV. Together, these results show that the ion energization in the transparent slab is
carried entirely by the longitudinal space-charge field that develops in the
standing-wave region.

\onecolumngrid
\twocolumngrid

\section{Two-dimensional simulation}
\label{sec:2d}
The interaction was also simulated in two-dimensional (2D3V) geometry, which allows the transverse field structure to evolve self-consistently and tests whether the standing wave and the longitudinal field persist when the transverse degrees of freedom are included. The laser, target and envelope parameters are identical to those of the 1D run, both pulses are injected as plane waves, uniform in $y$, and periodic boundary conditions are applied in the transverse direction over a width $L_y = 8\ \mu\mathrm{m}$ ($10\lambda_0$). The grid spacing is $\Delta x = \Delta y = \lambda_0/32$ and 64 macro-particles per cell are used for each species. A standard binomial filter is applied to the current density to suppress grid-scale noise, it reduces the amplitude at the laser wavelength by only about 1\%. The transverse box is much wider than the standing-wave period $\lambda_w/2 \approx 0.5\lambda_0$, so that transverse perturbations on the scale of the standing wave and of the electron skin depth can develop freely. Since the purpose of this run is to examine the field structure, it is followed up to $t = 200$~fs, i.e.\ through the formation of the standing wave and well into the flat top of the pulses.

\begin{figure}[H]
\centering
\includegraphics[width=\textwidth, height=9cm]{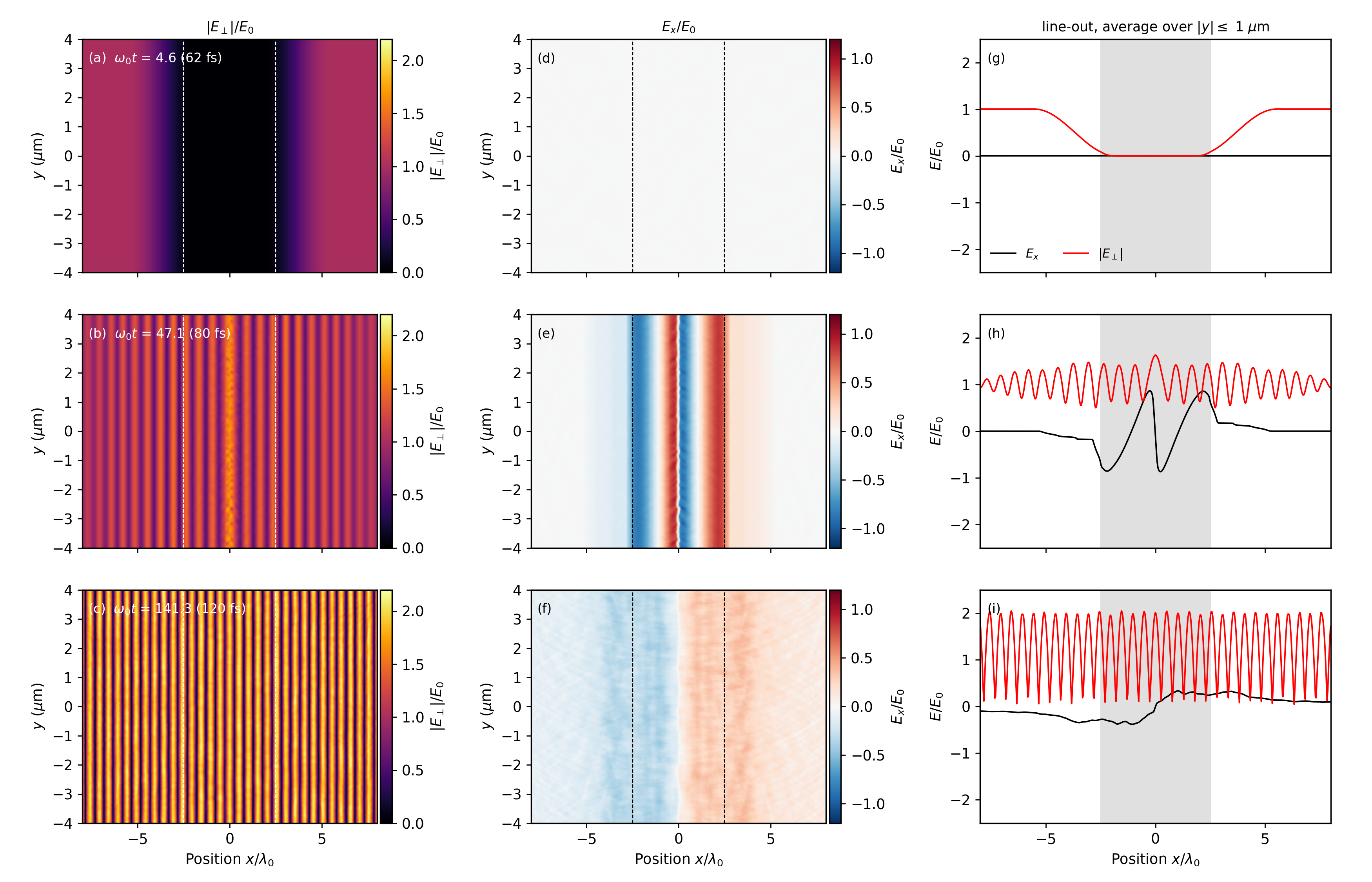}
\begin{minipage}{\textwidth}
\caption{Two-dimensional (2D3V) simulation with plane-wave pulses and periodic transverse boundaries ($L_y = 8\ \mu\mathrm{m}$), all other parameters are identical to those of Fig.~\ref{fig:phase_space}. Rows correspond to $t = 62$, 80 and 120~fs ($\omega_0 t \approx 4.6$, 47.1 and 141.3). (a)--(c) Transverse field amplitude $|E_\perp|/E_0$ and (d)--(f) longitudinal field $E_x/E_0$ in the $x$--$y$ plane, the dashed lines mark the initial slab boundaries. (g)--(i) Line-outs of $E_x$ (black) and $|E_\perp|$ (red), averaged over $|y| \le 1\ \mu\mathrm{m}$, the grey band marks the initial slab.}
\label{fig:2d}
\end{minipage}
\end{figure}

Figure~\ref{fig:2d} shows the transverse field amplitude $|E_\perp|$ and the longitudinal field $E_x$ in the $x$--$y$ plane at the same three stages as in Fig.~\ref{fig:phase_space}. At $t = 62$~fs [Figs.~\ref{fig:2d}(a) and \ref{fig:2d}(d)] the pulses have just reached the slab surfaces, and $E_x$ is still negligible everywhere. At $t = 80$~fs, when the two fronts meet, the modulation of $|E_\perp|$ inside the slab forms straight fringes across the whole transverse width [Fig.~\ref{fig:2d}(b)], and $E_x$ exhibits the same structure as in the 1D simulation, extending uniformly along $y$ [Fig.~\ref{fig:2d}(e)]. The only transverse structure is a weak, sub-micrometre corrugation of the compressed electron layer at the slab centre, which does not grow at later times. At $t = 120$~fs [Figs.~\ref{fig:2d}(c) and \ref{fig:2d}(f)], both fields remain uniform in $y$, apart from weak small-scale fluctuations of the slab-scale longitudinal field.

The line-outs averaged over $|y| \le 1\ \mu\mathrm{m}$ [Figs.~\ref{fig:2d}(g)--\ref{fig:2d}(i)] closely reproduce the 1D profiles of Figs.~\ref{fig:phase_space}(a)--\ref{fig:phase_space}(c). At $t = 80$~fs [Fig.~\ref{fig:2d}(h)], the longitudinal field reaches $|E_x| \approx 0.85\,E_0$, compared with $0.8$--$0.9\,E_0$ in 1D. At $t = 120$~fs [Fig.~\ref{fig:2d}(i)], it varies between about $-0.4\,E_0$ and $+0.3\,E_0$ across the slab, as in the 1D case.

\onecolumngrid
\twocolumngrid

\section{CONCLUSION}
\label{sec:conclusion}

In this work we have studied the interaction of two counter-propagating circularly polarized (CP) laser pulses with an initially unmagnetized, slightly overdense hydrogen slab, combining a relativistic fluid model with one-dimensional particle-in-cell (PIC) simulations. For the reference parameters ($a_0 = 5.0$, $\lambda_0 = 0.8\,\mu\mathrm{m}$, $n_0/n_c = 1.10$, $E_0 \simeq 2.01 \times 10^{13}\,\mathrm{V\,m^{-1}}$), the relativistic increase of the electron mass, $\gamma_0 = (1 + a_0^2)^{1/2} \simeq 5.10$, reduces the effective density to $n_0/(\gamma_0 n_c) \simeq 0.22$. The slab therefore becomes relativistically transparent, with a real in-plasma wavenumber $k/k_0 \simeq 0.89$, without any external magnetic field. Single-pulse simulations confirm this picture: an individual CP pulse crosses the $5\lambda_0$ slab, including its $0.4\,\mu\mathrm{m}$ density ramps, as a coherent traveling wave and retains about $98\%$ of its incident field amplitude. When the two pulses, which rotate in the same sense in the laboratory frame, overlap inside the plasma, they form a stationary standing wave with transverse antinodes of $|E_\perp|/E_0 \simeq 1.4$--$2.0$. During this stage, the ponderomotive force of the penetrating pulses drives electron charge separation and builds up a coherent, bipolar longitudinal field $E_x$. The analytical force-free model predicts $|E_{x,\mathrm{th}}|/E_0 \simeq 1.85$, while the PIC field reaches $|E_x|/E_0 \simeq 0.80$--$0.86$ ($E_x \simeq 1.6$--$1.7 \times 10^{13}\,\mathrm{V\,m^{-1}}$) during the flat-top overlap. The two values are of the same order. The analytical value should be regarded as an upper estimate, since it assumes a uniform, cold plasma in steady state, whereas the simulated plasma develops density cavitation at the antinodes, has a finite thickness, and evolves kinetically.

During standing-wave formation, the longitudinal field drives the ions in each half of the slab toward the center, forming two converging streams ($|v_{xi}|/c \simeq 0.036$ at $t = 80$~fs) that meet in a stagnation layer. In this layer, around $\omega_0 t \approx 100$, the ion velocity distribution broadens into a single peak, corresponding to a localized longitudinal ion temperature of $\approx 150$--$200$~eV (at $\lambda_0/40$ resolution). The ion heating is therefore localized and collisionless. The global energy balance shows that the ion energy grows steadily throughout the interaction and saturates at $\mathcal{E}_i/\mathcal{E}_0 \simeq 3.0\%$, while the electron energy reaches $\mathcal{E}_e/\mathcal{E}_0 \simeq 3.2\%$ near $t \approx 90$~fs, as the standing wave forms, and settles at $0.46\%$. At $t = 660$~fs the ions have a mean energy of 9.31~MeV and a cutoff of 49.7~MeV, compared with 1.39~MeV and 10.6~MeV for the electrons. Particle-resolved work integrals show that the longitudinal field performs all of the work on the ions. Additional simulations with $a_0 = 6$ and 7 show the same field structure indicating that these dynamics are not specific to the reference parameters. Two-dimensional simulations reproduce the standing wave and the longitudinal field obtained in 1D confirming that the one-dimensional dynamics remain robust against transverse effects.

Previous studies of standing-wave-driven ion heating in overdense plasmas have relied on a strong external magnetic field, which allows the laser to propagate as a whistler wave~\cite{Sano2019}. The present results show that relativistic transparency can take the place of the external field: the pulses penetrate the slab, a standing wave forms, and a strong longitudinal field develops in an unmagnetized plasma. Without magnetic confinement, however, the ion response is different: the heating remains confined to the stagnation layer, and the energy gained by the ions is predominantly directed rather than thermal. This suggests that magnetization plays an important role in determining the balance between ion heating and directed ion energization. The one-dimensional, planar geometry adopted here isolates the longitudinal dynamics that govern the standing-wave formation, the converging ion streams, and the stagnation layer, and two-dimensional simulations confirms that these dynamics persist when transverse plasma motion is included. The present results suggest that counter-propagating circularly polarized pulses in near-critical targets, such as gas jets or low-density foams, may offer a simple route to localized ion heating and energization without external magnetic fields, which may be of interest for laser-driven ion sources and for laboratory studies of ion heating in high-energy-density plasmas.

\end{document}